\documentclass[journal]{IEEEtran}
\usepackage{cite}
\usepackage{amsmath,amssymb,amsfonts}
\usepackage{bm}
\usepackage{graphicx}
\usepackage{booktabs}
\usepackage{algorithm}
\usepackage{algpseudocode}
\usepackage{xcolor}
\usepackage{url}

\newtheorem{theorem}{Theorem}
\newtheorem{proposition}{Proposition}
\newtheorem{lemma}{Lemma}
\newtheorem{corollary}{Corollary}

\newtheorem{remark}{Remark}
\newtheorem{assumption}{Assumption}

\newcommand{\rev}[1]{{\color{black}#1}}
\newcommand{\Hb}{\bar{\mathbf H}}
\newcommand{\Hc}{\check{\mathbf H}}
\newcommand{\Gb}{\bar{\mathbf G}}
\newcommand{\Ycal}{\mathcal Y}
\newcommand{\Hcal}{\mathcal H}
\newcommand{\Wcal}{\mathcal W}
\newcommand{\kr}{\diamond}
\newcommand{\vecop}{\operatorname{vec}}
\newcommand{\diag}{\operatorname{diag}}
\newcommand{\krank}{k}
\newcommand{\bT}{\mathbf b_{\mathrm T}}
\newcommand{\bR}{\mathbf b_{\mathrm R}}
\newcommand{\yT}{\mathbf y_{\mathrm T}}
\newcommand{\yR}{\mathbf y_{\mathrm R}}
\newcommand{\NT}{N_{\mathrm T}}
\newcommand{\NR}{N_{\mathrm R}}
\newcommand{\Ncp}{N_{\mathrm{cp}}}
\newcommand{\jj}{\jmath}

\begin{document}

\title{Tensor-Based Parametric Channel Estimation for FIM-Aided Doubly-Dispersive MIMO Systems}

\author{Andr\'e L. F. de Almeida, Kuranage Roche Rayan Ranasinghe, Giuseppe Thadeu Freitas de Abreu
\thanks{A. L. F. de Almeida is with the Wireless Telecom Research Group (GTEL), Federal University of Cear\'a (UFC), Fortaleza, Brazil (e-mail: andre@gtel.ufc.br).}
\thanks{K. R. R. Ranasinghe and G. T. F. de Abreu are with the School of Computer Science and Engineering, Constructor University (previously Jacobs University Bremen), Campus Ring 1, 28759 Bremen, Germany (emails: \{kranasinghe, gabreu\}@constructor.university).}\vspace{-2ex}}

\maketitle

\begin{abstract}
Flexible intelligent metasurfaces (FIMs) reconfigure their three-dimensional shape, making the channel a nonlinear function of surface geometry. 
We show that the FIM-parameterized doubly-dispersive (DD) multiple-input multiple-output (MIMO) channel is an exact rank-$P$ canonical polyadic (CP) tensor, $P$ being the number of paths, and that Kronecker-structured training turns the received pilots into a third-order CP tensor whose factors collect the delay-Doppler signatures, the receive steering vectors, and the transmit steering vectors modulated by an inter-frame Doppler progression that per-frame models neglect. 
A unitary transform covers orthogonal frequency division multiplexing (OFDM), orthogonal time-frequency space (OTFS), and affine frequency division multiplexing (AFDM), so that identifiability and the Cram\'er-Rao bound (CRB) depend on the waveform only through the induced time-domain pilot. 
Kruskal's condition yields the training length, and a geometric analysis shows that planar arrays suffer a mirror ambiguity, whereas any non-planar FIM, and more generally any structure with non-coplanar elements, has an almost everywhere injective steering manifold. 
We develop closed-form, dictionary-free CP-based estimators refined by nonlinear least squares and derive parametric, channel-level, and shape-dependent prediction CRBs. 
Simulations show that the proposed estimator attains the CRB, whereas per-frame tensor, compressive-sensing, and subspace baselines saturate.
\end{abstract}

\renewcommand\baselinestretch{.9}

\section{Introduction}
\IEEEPARstart{N}{ext}-generation wireless systems will operate in high-mobility scenarios, such as vehicle-to-everything, unmanned aerial vehicle, and low-earth-orbit links, whose channels are doubly dispersive (DD), i.e., simultaneously selective in time and frequency~\cite{Giordani2020,Bliss2013}. The delay--Doppler structure of such channels has motivated waveforms tailored to it, notably orthogonal time-frequency space (OTFS)~\cite{Hadani2017} and affine frequency division multiplexing (AFDM)~\cite{Bemani2023}, which, together with orthogonal frequency division multiplexing (OFDM), are being considered for integrated sensing and communications (ISAC)~\cite{Liu2022ISAC,Rou2024SPM}.

\rev{Reconfigurable electromagnetic structures, such as reconfigurable intelligent surfaces (RISs) and stacked intelligent metasurfaces (SIMs)~\cite{An2024SIM}, have emerged as a means to shape the propagation environment. The more recent flexible intelligent metasurface (FIM) paradigm goes one step further: the radiating elements can be displaced along the surface normal, so that the array \emph{morphs its three-dimensional shape}~\cite{Bai2022Nature,An2025FIMMISO,An2025FIMMIMO}. Compared with rigid arrays of equal size, FIMs substantially increase MIMO capacity~\cite{An2025FIMMIMO} and multi-target sensing power~\cite{Teng2025FIMsensing}, and their shapes can be optimized to reduce the sensing Cram\'er-Rao bound (CRB)~\cite{Zhang2026FIMCRB}. In DD settings, FIMs have recently been incorporated into a FIM-parameterized DD (FPDD) MIMO channel model with unified input--output (I/O) relations for OFDM, OTFS, and AFDM, and their shapes have been optimized for bistatic ISAC~\cite{MoralesSandoval2026,Ranasinghe2026FIM,RanasingheSIMISAC2025ASILOMAR}, following metasurface-parameterized DD models for RIS and SIM~\cite{Ranasinghe2025MetaDD,Ranasinghe2025SIMDD}.}

\rev{A common premise of these works is the availability of channel state information (CSI). For DD waveforms with rigid arrays, CSI is typically acquired with embedded delay--Doppler pilots~\cite{Raviteja2019} or by sparse recovery over delay--Doppler--angle dictionaries~\cite{Shen2019OTFS,RanasingheJCDE2025TWC}. For FIMs, CSI acquisition is a distinctly \emph{parametric} problem: element displacements enter the phase of every path through the array manifold, so the channel observed under one shape is not the channel under another. What is needed are the physical parameters (gains, delays, Dopplers, and angles of departure and arrival), from which the channel can be synthesized for any shape.}

\rev{This problem has only recently been addressed. In~\cite{Yang2026FIM}, measurements collected over several element-movement configurations are combined into a compressive-sensing problem, and in~\cite{Jiang2025FIM}, the deformation is designed to improve the sensing matrix of orthogonal matching pursuit (OMP). Model-based and neural-operator estimators of the shape-to-channel map are developed in~\cite{Xiao2026FIM}. Closest to our approach, \cite{Romano2026FIM} casts narrowband dual-FIM MIMO channel estimation as a PARAFAC model whose uniqueness relies on morphing both surfaces over successive training slots. To the best of our knowledge, none of these works considers DD channels, and most of them obtain diversity by morphing the surface during training, which is undesirable in DD channels, where the delay--Doppler domain itself offers a natural source of diversity.}

\rev{Tensor decompositions are a natural tool for exploiting this diversity. The canonical polyadic (CP) decomposition, also known as PARAFAC~\cite{Harshman1970,Kolda2009,Sidiropoulos2017}, is essentially unique under mild conditions~\cite{Kruskal1977,Sidiropoulos2000Nway}, and efficient algorithms and software are available to compute it~\cite{Sorber2013optim,Tensorlab3}. This uniqueness has been exploited in blind and semi-blind MIMO receivers~\cite{Sidiropoulos2000CDMA,Favier2014Overview,RanasingheBlind2025WCNC}, in millimeter-wave MIMO-OFDM channel estimation~\cite{Zhou2017mmWaveTensor}, and in channel estimation for RIS and beyond-diagonal RIS~\cite{deAraujo2021JSTSP,deAlmeida2025BDRIS}, SIMs~\cite{deAlmeida2026TenSIM}, and surfaces with movable elements, such as fluid RISs and movable intelligent surfaces~\cite{Magalhaes2026FRIS,Alcantara2026MIS}. For DD and ISAC settings, CP models whose modes collect the delay--Doppler signatures and the array responses have been proposed for massive MIMO~\cite{Zhang2024ISACtensor} and AFDM-based sensing~\cite{Luo2025AFDMtensor,Chen2026AFDMtensor}, a CP-based parametric estimator for time-varying MIMO-OFDM channels with fully digital and hybrid receivers is developed in~\cite{Pinto2026CPTV}, and a tensor-train model for MIMO-AFDM with fractional delay and Doppler is proposed in~\cite{Wang2026AFDMTT}. These models assume a specific waveform and rigid arrays. To the best of our knowledge, the tensor structure of FIM-aided DD channels has not been explored, and the role of the FIM \emph{shape} in identifiability has been examined only empirically via the morphing range~\cite{Romano2026FIM}.}

\vspace{-2ex}
\subsection{Contributions}
\rev{This paper develops a unified tensor framework for parametric channel estimation in FIM-aided DD MIMO systems, with the following contributions.}
\begin{itemize}
\item \rev{\textbf{Unified tensor models.} We show that the FPDD channel of~\cite{MoralesSandoval2026} is, up to a known permutation, an exact rank-$P$ CP tensor (Proposition~\ref{prop:channelCP}), and that Kronecker-structured training turns the received pilots into a third-order CP tensor (Theorem~\ref{thm:rxCP}), which is a Tucker compression of the channel tensor when Doppler is constant across frames and otherwise acquires a Hadamard-type inter-frame Doppler coupling. A unitary mode-1 transform covers OFDM, OTFS, and AFDM, so that identifiability and the CRB depend on the waveform only through the induced time-domain pilot (Proposition~\ref{prop:invariance}).}
\item \rev{\textbf{Two-level identifiability.} At the factor level, Kruskal's condition gives the minimum number of training frames (Corollary~\ref{cor:M}). At the manifold level, every planar surface, including rigid arrays, suffers a mirror ambiguity, whereas every non-planar FIM shape yields an almost-everywhere injective steering manifold (Proposition~\ref{prop:planar}, Theorem~\ref{thm:injective}); 2$\times$2 FIMs and Kronecker-preserving shapes are characterized as well (Corollary~\ref{cor:twist}, Lemma~\ref{lem:separable}). The ambiguity is benign for communication at the training shape but fatal for sensing and for channel prediction at other shapes (Proposition~\ref{prop:prediction}).}
\item \rev{\textbf{Arbitrary discrete structures.} The framework holds for any discrete electromagnetic structure described by element positions and a known linear wave-domain map, including rigid and movable-antenna arrays, SIMs, and hybrid transceivers (Section~\ref{sec:general}), whose manifold-level identifiability depends only on whether the element positions are coplanar (Corollary~\ref{cor:general}).}
\item \rev{\textbf{Estimators and bounds.} We propose a closed-form SOMP--KRF estimator and a dictionary-free CP-ALS estimator, both followed by parameter extraction that exploits intra-frame (coarse) and inter-frame (fine) Doppler information and by a nonlinear least-squares (NLS) refinement. We derive the parametric CRB, a channel-level NMSE bound, and a shape-dependent bound for channel prediction at unseen FIM shapes, and show numerically that SOMP--KRF + NLS attains the CRB from moderate SNR, whereas structured-CPD, compressive-sensing, subspace, and per-frame tensor baselines saturate (Section~\ref{sec:sim}).}
\end{itemize}

\subsection{Organization and Notation}
\rev{Sections~\ref{sec:model}--\ref{sec:crb} present the system model, the tensor models, the identifiability analysis, the estimators, and the CRBs, respectively. Section~\ref{sec:sim} presents numerical results, and Section~\ref{sec:concl} concludes.}

Scalars, column vectors, matrices, and tensors are denoted by $a$, $\mathbf a$, $\mathbf A$, and $\mathcal A$, respectively. $(\cdot)^{\mathsf T}$, $(\cdot)^{*}$, $(\cdot)^{\mathsf H}$, and $(\cdot)^{\dagger}$ denote transpose, conjugate, Hermitian transpose, and Moore--Penrose pseudo-inverse. The symbols $\otimes$, $\kr$, $\odot$, and $\circ$ denote the Kronecker, column-wise Khatri--Rao, Hadamard, and outer products, respectively, so that $\mathbf A\kr\mathbf B=[\mathbf a_1\otimes\mathbf b_1,\ldots,\mathbf a_P\otimes\mathbf b_P]$. A third-order CP tensor is written $\mathcal X=[\![\mathbf A,\mathbf B,\mathbf C]\!]=\sum_{p}\mathbf a_p\circ\mathbf b_p\circ\mathbf c_p$, and its mode-$n$ unfoldings follow the convention of~\cite{Kolda2009}: $\mathbf X_{(1)}=\mathbf A(\mathbf C\kr\mathbf B)^{\mathsf T}$, $\mathbf X_{(2)}=\mathbf B(\mathbf C\kr\mathbf A)^{\mathsf T}$, and $\mathbf X_{(3)}=\mathbf C(\mathbf B\kr\mathbf A)^{\mathsf T}$, with $\vecop(\mathcal X)=\sum_p\mathbf c_p\otimes\mathbf b_p\otimes\mathbf a_p$. $\times_n$ is the mode-$n$ product. $\krank_{\mathbf A}$ denotes the Kruskal rank of $\mathbf A$. $\mathbf I_N$ and $\mathbf F_N$ are the $N\times N$ identity and unitary DFT matrices, $\mathbf K_{m,n}$ is the commutation matrix such that $\mathbf K_{m,n}\vecop(\mathbf X)=\vecop(\mathbf X^{\mathsf T})$ for $\mathbf X\in\mathbb C^{m\times n}$, $\mathbf 1$ is the all-ones vector, $\langle\mathbf A,\mathbf B\rangle=\mathrm{tr}(\mathbf A^{\mathsf H}\mathbf B)$, $\jj=\sqrt{-1}$, and $\mathbb S^2$ is the unit sphere in $\mathbb R^3$.

\section{System Model}\label{sec:model}

\begin{figure*}[t]
\centering
\includegraphics{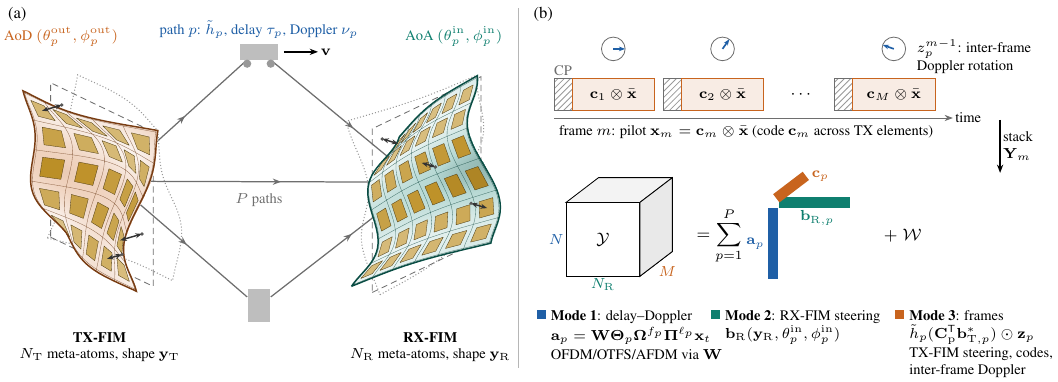}
\vspace{-2ex}
\caption{\rev{System model. (a) FIM-aided DD MIMO link: path $p$ has gain $\tilde h_p$, delay $\tau_p$, Doppler shift $\nu_p$, AoD, and AoA, and the steering vectors depend on the FIM shapes $\yT$ and $\yR$; double arrows indicate displacements along the normal of the rest plane (dashed), and the dotted outline shows another admissible shape. (b) Kronecker-structured training over $M$ frames (hatched: prefix) and the resulting CP model~\eqref{eq:rxCP}; colors identify the quantity carried by each mode, and the phasors depict the inter-frame Doppler progression $z_p^{m-1}$.}}
\label{fig:system}
\vspace{-4ex}
\end{figure*}

We consider a point-to-point link in which both the transmitter (TX) and the receiver (RX) are equipped with an FIM, and the propagation environment comprises $P$ resolvable paths~\cite{MoralesSandoval2026}. As in bistatic ISAC~\cite{MoralesSandoval2026}, the RX may use the estimated parameters for both data detection and sensing (e.g., angle-of-arrival estimation).

\subsection{FIM Geometry and Array Response}
Each FIM is a uniform planar array (UPA) with $B=B_xB_z$ elements on a half-wavelength grid in the $x$--$z$ plane, $d_x=d_z=\lambda/2$, where $\lambda$ is the carrier wavelength. Element $b\in\{1,\ldots,B\}$ is located at $\mathbf p_b=[x_b,y_b,z_b]^{\mathsf T}$, with $x_b=d_x\,\mathrm{mod}(b-1,B_x)$ and $z_b=d_z\lfloor (b-1)/B_x\rfloor$. The FIM can displace each element along the surface normal,
\begin{equation}
y_{\min}\le y_b\le y_{\max},\qquad b=1,\ldots,B,
\end{equation}
so that its shape is fully described by $\mathbf y=[y_1,\ldots,y_B]^{\mathsf T}$; we write $\mathbf x=[x_1,\ldots,x_B]^{\mathsf T}$ and $\mathbf z=[z_1,\ldots,z_B]^{\mathsf T}$. For an elevation $\theta\in[0,\pi]$ and an azimuth $\phi\in[-\pi/2,\pi/2]$, we define the direction cosines
\begin{equation}
\mathbf d(\theta,\phi)\triangleq[u,v,w]^{\mathsf T}=[\sin\theta\cos\phi,\ \sin\theta\sin\phi,\ \cos\theta]^{\mathsf T}\in\mathbb S^2 .
\end{equation}
The array response is
\begin{equation}\label{eq:steer}
\mathbf b(\mathbf y,\theta,\phi)=\tfrac{1}{\sqrt B}\exp\!\big(\jj\kappa(u\,\mathbf x+v\,\mathbf y+w\,\mathbf z)\big),\qquad \kappa\triangleq 2\pi/\lambda,
\end{equation}
where $\exp(\cdot)$ acts element-wise. Here, the normalization factor $\sqrt{\NT\NR/P}$ of~\cite{Ranasinghe2026FIM,MoralesSandoval2026} is absorbed into the path gains $\tilde h_p$ defined below. 

Writing $\mathbf a_x(u)$ and $\mathbf a_z(w)$ for the uniform linear array responses along $x$ and $z$, \eqref{eq:steer} can be factored as
\begin{equation}\label{eq:steer_kron}
\mathbf b(\mathbf y,\theta,\phi)=\big(\mathbf a_z(w)\otimes\mathbf a_x(u)\big)\odot e^{\jj\kappa v\mathbf y}.
\end{equation}
For a rigid array ($\mathbf y=\mathbf 0$), the response reduces to the Kronecker (Vandermonde-structured) UPA response, which depends only on $(u,w)$. The FIM shape enters through the Hadamard factor $e^{\jj\kappa v\mathbf y}$, which couples the geometry to the out-of-plane direction cosine $v$. The TX and RX FIMs have $\NT$ and $\NR$ elements and shapes $\yT$ and $\yR$, respectively, and their responses are denoted $\bT(\cdot)$ and $\bR(\cdot)$. Fig.~\ref{fig:fim}(a) illustrates the geometry.

\subsection{Generalization to Arbitrary Electromagnetic Structures}\label{sec:general}
\rev{Except for~\eqref{eq:steer_kron}, Corollary~\ref{cor:twist}, and Lemma~\ref{lem:separable}, our results depend neither on the UPA grid nor on the morphing mechanism, but only on each path being observed through known, direction-parameterized responses at the TX and the RX.} Consider any structure of $B$ discrete radiating elements at positions $\mathbf p_b(\bm\zeta)\in\mathbb R^3$, collected in $\mathbf Q(\bm\zeta)\triangleq[\mathbf p_1(\bm\zeta),\ldots,\mathbf p_B(\bm\zeta)]^{\mathsf T}\in\mathbb R^{B\times3}$, where $\bm\zeta$ denotes its configuration (shape, element positions, or phase profiles). Its response is
\begin{equation}\label{eq:steer_gen}
\mathbf b(\bm\zeta,\mathbf d)=\tfrac{1}{\sqrt B}\,\bm\Psi(\bm\zeta)\big(\mathbf g(\mathbf d)\odot e^{\jj\kappa\mathbf Q(\bm\zeta)\mathbf d}\big),
\end{equation}
where $\mathbf g(\mathbf d)\in\mathbb C^{B}$ collects the element patterns and $\bm\Psi(\bm\zeta)\in\mathbb C^{N_{\mathrm a}\times B}$ is a known linear map from the $B$ elements to the $N_{\mathrm a}$ ports. The FIM~\eqref{eq:steer} is the special case $\mathbf Q=[\mathbf x,\mathbf y,\mathbf z]$, $\bm\Psi=\mathbf I_B$, and $\mathbf g=\mathbf 1$. Rigid and conformal arrays, as well as movable- and fluid-antenna arrays~\cite{Zhu2024MA,Wong2021FAS}, have other position matrices $\mathbf Q$. A stacked intelligent metasurface (SIM) has $\bm\Psi$ equal to the product of its layer phase-shift and inter-layer diffraction matrices, and $\mathbf Q$ collects the positions of its outermost layer~\cite{An2024SIM,Ranasinghe2025SIMDD}. Mutual coupling and analog combining (Remark~\ref{rem:hybrid}) also enter through $\bm\Psi$. Moreover, in the far field, every cascaded path through a reconfigurable intelligent surface (RIS) in the environment is again of the form~\eqref{eq:Hcont} below, with the RIS phase profile absorbed into its gain~\cite{Ranasinghe2025MetaDD,Ranasinghe2025SIMDD}. With $\bT$ and $\bR$ given by~\eqref{eq:steer_gen}, and with $\NT$ and $\NR$ denoting the numbers of ports, all results of Sections~\ref{sec:tensor}, \ref{sec:alg}, and~\ref{sec:crb} hold verbatim. For isotropic elements, the steering derivatives become $\partial\mathbf b/\partial\vartheta=\frac{\jj\kappa}{\sqrt B}\bm\Psi\big((\mathbf Q\,\partial\mathbf d/\partial\vartheta)\odot e^{\jj\kappa\mathbf Q\mathbf d}\big)$, $\vartheta\in\{\theta,\phi\}$. The manifold-level analysis of Section~\ref{sec:ident} extends as stated in Corollary~\ref{cor:general}. Continuous-aperture arrays, whose response is a function, are left for future work.

\vspace{-2ex}
\subsection{FIM-Parameterized Doubly-Dispersive Channel}
The time-varying impulse response of the MIMO channel is~\cite{MoralesSandoval2026}
\begin{equation}\label{eq:Hcont}
\begin{split}\mathbf H(t,\tau)={}&\sum_{p=1}^{P}\tilde h_p\,e^{\jj2\pi\nu_p t}\,\delta(\tau-\tau_p)\\&\times\bR(\yR,\theta_p^{\mathrm{in}},\phi_p^{\mathrm{in}})\,\bT^{\mathsf H}(\yT,\theta_p^{\mathrm{out}},\phi_p^{\mathrm{out}}),\end{split}
\end{equation}
where $\tilde h_p$, $\tau_p$, and $\nu_p$ are the complex gain, delay, and Doppler shift of the $p$th path, and $(\theta_p^{\mathrm{in}},\phi_p^{\mathrm{in}})$ and $(\theta_p^{\mathrm{out}},\phi_p^{\mathrm{out}})$ are its angles of arrival (AoA) and departure (AoD). We write $\mathbf b_{\mathrm R,p}\triangleq\bR(\yR,\theta_p^{\mathrm{in}},\phi_p^{\mathrm{in}})$ and $\mathbf b_{\mathrm T,p}\triangleq\bT(\yT,\theta_p^{\mathrm{out}},\phi_p^{\mathrm{out}})$ for brevity. With sampling period $T_s=1/F_S$ and $N$-sample blocks, the normalized delay and Doppler are $\ell_p=\tau_p/T_s$ and $f_p=N\nu_pT_s$.

\begin{figure}[t]
\centering
\includegraphics{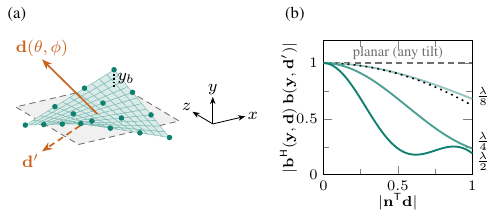}
\vspace{-2ex}
\caption{\rev{(a) $4\times4$ saddle FIM with elements displaced by $y_b$ from the rigid plane (dashed), a direction $\mathbf d(\theta,\phi)$, and its mirror image $\mathbf d'$. (b) Coherence~\eqref{eq:twin} between $\mathbf d$ and $\mathbf d'$ versus the out-of-plane direction cosine, for planar shapes and saddles $y_{i,j}=A(2i-3)(2j-3)/9$ with peak displacement $A\in\{\lambda/8,\lambda/4,\lambda/2\}$ (dotted: small-depth approximation in~\eqref{eq:twin} for $A=\lambda/8$).}}
\vspace{-4ex}
\label{fig:fim}
\end{figure}

\vspace{-2ex}
\subsection{Unified I/O Relation for OFDM, OTFS, and AFDM}
Each TX element $u$ transmits an $N$-sample block $\mathbf s_u\in\mathbb C^{N}$ preceded by a cyclic (or chirp-periodic) prefix of length $\Ncp\ge\ell_{\max}$. After prefix removal, the samples at RX element $v$ are $\mathbf r_v=\sum_{u}\sum_p[\Hc_p]_{v,u}\mathbf G_p\mathbf s_u+\mathbf w_v$~\cite{Rou2024SPM,MoralesSandoval2026}. Stacking $\mathbf r=[\mathbf r_1^{\mathsf T},\ldots,\mathbf r_{\NR}^{\mathsf T}]^{\mathsf T}$ and $\mathbf s=[\mathbf s_1^{\mathsf T},\ldots,\mathbf s_{\NT}^{\mathsf T}]^{\mathsf T}$, we obtain
\vspace{-1ex}
\begin{equation}\label{eq:io_time}
\vspace{-1ex}
\mathbf r=\sum_{p=1}^{P}\big(\Hc_p\otimes\mathbf G_p\big)\mathbf s+\mathbf w,\qquad \Hc_p\triangleq\tilde h_p\,\mathbf b_{\mathrm R,p}\mathbf b_{\mathrm T,p}^{\mathsf H},
\end{equation}
where $\mathbf G_p\triangleq\bm\Theta_p\bm\Omega^{f_p}\bm\Pi^{\ell_p}\in\mathbb C^{N\times N}$. Here, $\bm\Pi$ is the forward cyclic shift matrix, $\bm\Omega\triangleq\diag(1,e^{\jj2\pi/N},\ldots,e^{\jj2\pi(N-1)/N})$ with $\bm\Omega^{f}=\diag(e^{\jj2\pi fn/N})_{n=0}^{N-1}$ for any real $f$\footnote{We adopt the sign convention $e^{+\jj2\pi\nu t}$ for the Doppler phase; \cite{Rou2024SPM,MoralesSandoval2026} use the conjugate convention, which only flips the sign of $f_p$.}, and $\bm\Theta_p$ is a diagonal prefix-phase matrix. Each waveform is characterized by a unitary demodulation matrix $\mathbf W\in\mathbb C^{N\times N}$. The TX element $u$ sends $\mathbf s_u=\mathbf W^{\mathsf H}\mathbf x_u$, where $\mathbf x_u$ is the symbol vector in the waveform domain, and the RX computes $\mathbf y_v=\mathbf W\mathbf r_v$. 

Since $(\mathbf I\otimes\mathbf W)(\Hc_p\otimes\mathbf G_p)(\mathbf I\otimes\mathbf W^{\mathsf H})=\Hc_p\otimes\mathbf W\mathbf G_p\mathbf W^{\mathsf H}$, the waveform-domain I/O relation is
\vspace{-1ex}
\begin{equation}\label{eq:io}
\vspace{-1ex}
\mathbf y=\Hb\,\mathbf x+\bar{\mathbf w},\qquad \Hb\triangleq\sum_{p=1}^{P}\Hc_p\otimes\Gb_p,\qquad \Gb_p\triangleq\mathbf W\mathbf G_p\mathbf W^{\mathsf H},
\end{equation}
where $\bar{\mathbf w}\sim\mathcal{CN}(\mathbf 0,\sigma^2\mathbf I)$. Table~\ref{tab:wf} lists $\mathbf W$ and $\bm\Theta_p$ for the three waveforms. For OTFS, $N=KK'$ with $K$ delay and $K'$ Doppler bins, and for AFDM $\bm\Lambda_c\triangleq\diag(e^{-\jj2\pi cn^2})_{n=0}^{N-1}$ with chirp parameters $c_1,c_2$~\cite{Bemani2023}.

\begin{table}[t]
\centering
\caption{Unified waveform description: $\Gb_p=\mathbf W\bm\Theta_p\bm\Omega^{f_p}\bm\Pi^{\ell_p}\mathbf W^{\mathsf H}$.}
\label{tab:wf}
\begin{tabular}{@{}lll@{}}
\toprule
Waveform & Demodulation $\mathbf W$ & Prefix phase $\bm\Theta_p$\\
\midrule
OFDM & $\mathbf F_N$ & $\mathbf I_N$\\
OTFS & $\mathbf F_{K'}\otimes\mathbf I_K$ & $\mathbf I_N$\\
AFDM & $\bm\Lambda_{c_2}\mathbf F_N\bm\Lambda_{c_1}$ & $\diag(\vartheta_{p,n})$, $\vartheta_{p,n}=1$ for $n\ge\ell_p$\\
\bottomrule
\end{tabular}
\\[2pt]
\footnotesize For AFDM, $\vartheta_{p,n}=e^{-\jj2\pi c_1(N^2+2N(n-\ell_p))}$ for $n<\ell_p$; $\bm\Theta_p=\mathbf I_N$ whenever $N$ is even and $2Nc_1\in\mathbb Z$~\cite{Bemani2023}.
\vspace{-4ex}
\end{table}

\subsection{Training Protocol and Inter-Frame Doppler}\label{sec:training}
Channel estimation uses $M$ consecutive pilot frames of duration $T_f=(N+\Ncp)T_s$. In frame $m\in\{1,\ldots,M\}$, the TX transmits a \emph{Kronecker-structured} pilot
\vspace{-1ex}
\begin{equation}\label{eq:pilot}
\vspace{-1ex}
\mathbf x_m=\mathbf c_m\otimes\bar{\mathbf x},
\end{equation}
i.e., a common waveform-domain pilot $\bar{\mathbf x}\in\mathbb C^N$ (with $\|\bar{\mathbf x}\|^2=N$) weighted across the TX elements by a spatial code $\mathbf c_m\in\mathbb C^{\NT}$ (with $\|\mathbf c_m\|=1$). We collect the codes in $\mathbf C_{\mathrm p}\triangleq[\mathbf c_1,\ldots,\mathbf c_M]\in\mathbb C^{\NT\times M}$. We adopt the following assumption.

\begin{assumption}\label{ass:main}
(a) The path parameters $\{\tilde h_p,\ell_p,f_p,\theta_p^{\mathrm{in}},\phi_p^{\mathrm{in}},\theta_p^{\mathrm{out}},\phi_p^{\mathrm{out}}\}$ are constant over the $M$ frames. (b) The FIM shapes $(\yT,\yR)$ are fixed during training, which is consistent with the electromechanical morphing timescale~\cite{Bai2022Nature,An2025FIMMIMO}; the effect of morphing on the path parameters is neglected~\cite{MoralesSandoval2026}. (c) Delays are integer, $\ell_p\in\{0,\ldots,\ell_{\max}\}$ with $\ell_{\max}\le\Ncp$, while Dopplers are fractional, $|f_p|\le f_{\max}$. (d) Both FIMs are fully digital, i.e., each element has its own RF chain (see Remark~\ref{rem:hybrid} for hybrid architectures).
\end{assumption}

Note that Assumption~\ref{ass:main}(a) does \emph{not} imply that the channel is identical in all frames. Frame $m$ starts at $t_m=(m-1)T_f$, so the factor $e^{\jj2\pi\nu_p t}$ in~\eqref{eq:Hcont} contributes the phase progression $e^{\jj2\pi\nu_p(m-1)T_f}=z_p^{m-1}$, with
\vspace{-1ex}
\begin{equation}\label{eq:zp}
\vspace{-1ex}
z_p\triangleq e^{\jj2\pi f_p\rho},\qquad \rho\triangleq\frac{N+\Ncp}{N}.
\end{equation}
The per-frame model~\eqref{eq:io} references each frame to its own start and therefore omits this progression. Accounting for it, the received pilot in frame $m$ is
\vspace{-1ex}
\begin{equation}\label{eq:ym}
\vspace{-1ex}
\mathbf y_m=\sum_{p=1}^{P}z_p^{m-1}\big(\Hc_p\otimes\Gb_p\big)(\mathbf c_m\otimes\bar{\mathbf x})+\bar{\mathbf w}_m .
\end{equation}
\rev{This progression is not negligible: for $f_p=0.43$ and $\rho=1.125$, it rotates the phase of a path by about $3$~rad per frame.}

\vspace{-2ex}
\section{Unified Tensor Models}\label{sec:tensor}

\rev{This section shows that the FPDD channel is an exact rank-$P$ CP tensor (Section~\ref{sec:chanCP}), that Kronecker-structured training carries this structure over to the received pilots, with modes carrying the delay--Doppler signatures, the RX steering vectors, and the TX steering vectors combined with the inter-frame Doppler progression (Section~\ref{sec:rxCPsub}), and that the waveform enters only through the time-domain pilot it induces (Section~\ref{sec:invariance}). Fig.~\ref{fig:system}(b) summarizes the model.}

\vspace{-2ex}
\subsection{CP Decomposition of the FPDD Channel}\label{sec:chanCP}

\begin{proposition}[Channel-domain CP model]\label{prop:channelCP}
Let $\bar{\mathbf g}_p\triangleq\vecop(\Gb_p)\in\mathbb C^{N^2}$ and $\bm\Gamma\triangleq\mathbf I_{\NT}\otimes\mathbf K_{N,\NR}\otimes\mathbf I_N$. Then
\begin{equation}\label{eq:chanCP}
\begin{split}&\vecop(\Hb)=\bm\Gamma\,\vecop(\Hcal),\\&\Hcal\triangleq\sum_{p=1}^{P}\tilde h_p\,\bar{\mathbf g}_p\circ\mathbf b_{\mathrm R,p}\circ\mathbf b_{\mathrm T,p}^{*}\in\mathbb C^{N^2\times\NR\times\NT},\end{split}
\end{equation}
i.e., up to the known permutation $\bm\Gamma$, the effective channel is a CP tensor of rank at most $P$ with factors $\bar{\mathbf G}=[\bar{\mathbf g}_1,\ldots,\bar{\mathbf g}_P]$, $\mathbf B_{\mathrm R}=[\mathbf b_{\mathrm R,1},\ldots,\mathbf b_{\mathrm R,P}]$, and $\mathbf B_{\mathrm T}^{*}\mathbf D_{\tilde h}$, where $\mathbf D_{\tilde h}=\diag(\tilde h_1,\ldots,\tilde h_P)$.
\end{proposition}
\begin{IEEEproof}
For $\mathbf A\in\mathbb C^{\NR\times\NT}$ and $\mathbf B\in\mathbb C^{N\times N}$, $\vecop(\mathbf A\otimes\mathbf B)=\bm\Gamma(\vecop(\mathbf A)\otimes\vecop(\mathbf B))$~\cite[Lemma~2.13]{Hjorungnes2011},~\cite[Ch.~3]{Magnus2019}. With $\vecop(\Hc_p)=\tilde h_p(\mathbf b_{\mathrm T,p}^{*}\otimes\mathbf b_{\mathrm R,p})$, we obtain $\vecop(\Hb)=\bm\Gamma\sum_p\tilde h_p\,\mathbf b_{\mathrm T,p}^{*}\otimes\mathbf b_{\mathrm R,p}\otimes\bar{\mathbf g}_p=\bm\Gamma\vecop(\Hcal)$.
\end{IEEEproof}

\rev{Proposition~\ref{prop:channelCP} rearranges a Kronecker-sum matrix into a low-rank tensor~\cite{VanLoan1993}: the $\NR\NT N^2$ entries of $\Hb$ are governed by $P$ rank-one terms. However, exploiting~\eqref{eq:chanCP} directly requires $\Hb$ itself, whose unstructured least-squares (LS) estimate from $\mathbf Y=\Hb\mathbf X+\bar{\mathbf W}$ requires at least $N\NT$ training frames. The CP structure is more useful when applied to the received pilots.}

\vspace{-2ex}
\subsection{Received-Pilot CP Model}\label{sec:rxCPsub}
Let $\mathbf Y_m\in\mathbb C^{N\times\NR}$ be such that $\vecop(\mathbf Y_m)=\mathbf y_m$, and let $\Ycal\in\mathbb C^{N\times\NR\times M}$ be the tensor whose $m$th frontal slice is $\mathbf Y_m$.

\begin{theorem}[Received-pilot CP model]\label{thm:rxCP}
Under the training~\eqref{eq:pilot} and Assumption~\ref{ass:main},
\vspace{-1ex}
\begin{equation}\label{eq:rxCP}
\vspace{-1ex}
\Ycal=\sum_{p=1}^{P}\mathbf a_p\circ\mathbf b_{\mathrm R,p}\circ\mathbf c_p+\Wcal=[\![\mathbf A,\mathbf B_{\mathrm R},\mathbf C]\!]+\Wcal,
\end{equation}
where $\Wcal$ has i.i.d. $\mathcal{CN}(0,\sigma^2)$ entries and the factors are
\begin{align}
\mathbf a_p&=\Gb_p\bar{\mathbf x}=\mathbf W\bm\Theta_p\bm\Omega^{f_p}\bm\Pi^{\ell_p}\mathbf x_t,\quad \mathbf x_t\triangleq\mathbf W^{\mathsf H}\bar{\mathbf x},\label{eq:ap}\\
\mathbf c_p&=\tilde h_p\,\big(\mathbf C_{\mathrm p}^{\mathsf T}\mathbf b_{\mathrm T,p}^{*}\big)\odot\mathbf z_p,\quad \mathbf z_p\triangleq[1,z_p,\ldots,z_p^{M-1}]^{\mathsf T}.\label{eq:cp}
\end{align}
The unfoldings are $\mathbf Y_{(1)}=\mathbf A(\mathbf C\kr\mathbf B_{\mathrm R})^{\mathsf T}+\mathbf W_{(1)}$, $\mathbf Y_{(2)}=\mathbf B_{\mathrm R}(\mathbf C\kr\mathbf A)^{\mathsf T}+\mathbf W_{(2)}$, and $\mathbf Y_{(3)}=\mathbf C(\mathbf B_{\mathrm R}\kr\mathbf A)^{\mathsf T}+\mathbf W_{(3)}$.
\end{theorem}
\begin{IEEEproof}
By the mixed-product property, $(\Hc_p\otimes\Gb_p)(\mathbf c_m\otimes\bar{\mathbf x})=\Hc_p\mathbf c_m\otimes\Gb_p\bar{\mathbf x}=\tilde h_p(\mathbf b_{\mathrm T,p}^{\mathsf H}\mathbf c_m)\,\mathbf b_{\mathrm R,p}\otimes\mathbf a_p$. Since $\mathbf b_{\mathrm R,p}\otimes\mathbf a_p=\vecop(\mathbf a_p\circ\mathbf b_{\mathrm R,p})$, \eqref{eq:ym} gives $\mathbf Y_m=\sum_p\tilde h_pz_p^{m-1}(\mathbf b_{\mathrm T,p}^{\mathsf H}\mathbf c_m)\,\mathbf a_p\circ\mathbf b_{\mathrm R,p}$. Moreover, $\mathbf b_{\mathrm T,p}^{\mathsf H}\mathbf c_m=[\mathbf C_{\mathrm p}^{\mathsf T}\mathbf b_{\mathrm T,p}^{*}]_m$, which yields~\eqref{eq:rxCP}--\eqref{eq:cp}. The noise is white because $\mathbf W$ is unitary.
\end{IEEEproof}

\rev{As illustrated in Fig.~\ref{fig:system}(b), mode~1 of $\Ycal$ carries the delay--Doppler signatures of the paths as seen through the pilot, mode~2 the RX-FIM steering vectors, and mode~3 the projections of the TX-FIM steering vectors onto the training codes, modulated by the inter-frame Doppler progression.}

\begin{corollary}[Training as Tucker compression]\label{cor:tucker}
If $z_p=1$ for all $p$ (no inter-frame Doppler), then
\vspace{-1ex}
\begin{equation}\label{eq:tucker}
\vspace{-1ex}
\Ycal=\Hcal\times_1\big(\bar{\mathbf x}^{\mathsf T}\otimes\mathbf I_N\big)\times_3\mathbf C_{\mathrm p}^{\mathsf T}+\Wcal .
\end{equation}
\end{corollary}
\begin{IEEEproof}
$(\bar{\mathbf x}^{\mathsf T}\otimes\mathbf I_N)\vecop(\Gb_p)=\vecop(\Gb_p\bar{\mathbf x})=\mathbf a_p$, and mode-3 multiplication by $\mathbf C_{\mathrm p}^{\mathsf T}$ maps $\mathbf b_{\mathrm T,p}^{*}$ to $\mathbf C_{\mathrm p}^{\mathsf T}\mathbf b_{\mathrm T,p}^{*}$.
\end{IEEEproof}

\rev{Hence, without inter-frame Doppler, Kronecker-structured training is a multilinear compression of $\Hcal$: the pilot compresses mode~1 from $N^2$ to $N$, and the codes compress mode~3 from $\NT$ to $M$. With inter-frame Doppler, the mode-3 compression $\mathbf c_p=\tilde h_p\diag(\mathbf z_p)\mathbf C_{\mathrm p}^{\mathsf T}\mathbf b_{\mathrm T,p}^{*}$ becomes path dependent, which breaks the Tucker link but preserves the CP structure. The codes can then no longer be removed by left-multiplying $\mathbf Y_{(3)}$ by $(\mathbf C_{\mathrm p}^{\mathsf T})^{\dagger}$, and $f_p$ is shared by modes~1 and~3. This coupling is an asset, since $\mathbf z_p$ extends the Doppler aperture from one frame to $M$ frames (Section~\ref{sec:alg}).}

\vspace{-2ex}
\subsection{Waveform Invariance}\label{sec:invariance}
\rev{Theorem~\ref{thm:rxCP} covers OFDM, OTFS, and AFDM through $\mathbf W$ in~\eqref{eq:ap}. From an estimation standpoint, the waveform only matters through the time-domain pilot it induces.}

\begin{proposition}[Waveform invariance]\label{prop:invariance}
Consider two waveforms with unitary demodulation matrices $\mathbf W_1$ and $\mathbf W_2$, pilots satisfying $\mathbf W_1^{\mathsf H}\bar{\mathbf x}_1=\mathbf W_2^{\mathsf H}\bar{\mathbf x}_2=\mathbf x_t$, and identical prefix phases $\{\bm\Theta_p\}$. Then $\Ycal^{(2)}\overset{d}{=}\Ycal^{(1)}\times_1(\mathbf W_2\mathbf W_1^{\mathsf H})$. Consequently, (i) the Kruskal ranks of all factors, and hence the CP identifiability, coincide; (ii) the Fisher information matrix of the path parameters, and hence the CRB, coincide; and (iii) every estimator that is equivariant to unitary mode-1 transformations, such as ALS, SOMP with a correspondingly transformed dictionary, or NLS, returns identical parameter estimates.
\end{proposition}
\begin{IEEEproof}
From~\eqref{eq:ap}, $\mathbf A^{(i)}=\mathbf W_i\mathbf A_t$ with $\mathbf A_t=[\bm\Theta_p\bm\Omega^{f_p}\bm\Pi^{\ell_p}\mathbf x_t]_p$, while $\mathbf B_{\mathrm R}$ and $\mathbf C$ do not depend on the waveform. Unitary transformations preserve Kruskal ranks and the white-noise distribution, which proves the first claim and (i). For (ii), the Jacobian satisfies $\mathbf J^{(2)}=(\mathbf I_{M\NR}\otimes\mathbf W_2\mathbf W_1^{\mathsf H})\mathbf J^{(1)}$, so $\mathbf J^{(2)\mathsf H}\mathbf J^{(2)}=\mathbf J^{(1)\mathsf H}\mathbf J^{(1)}$. Claim (iii) follows by construction.
\end{IEEEproof}

\rev{Intuitively, a unitary $\mathbf W$ only changes the coordinates of the $N$ received samples and preserves inner products, hence the noise statistics, the separability of the paths, and the information about the parameters. Differences among OFDM, OTFS, and AFDM in channel estimation are therefore differences among their natural pilots, through the discrete ambiguity function of $\mathbf x_t$,}
\vspace{-1ex}
\begin{align}\label{eq:ambig}
\langle\mathbf a(\ell,f),\mathbf a(\ell',f')\rangle &=\sum_{n=0}^{N-1}\vartheta_{\ell,n}^{*}\vartheta_{\ell',n}\,x_t^{*}[n-\ell]\,x_t[n-\ell'] \nonumber\\
&\times e^{\jj2\pi(f'-f)n/N},
\end{align}
where $\mathbf a(\ell,f)\triangleq\mathbf W\bm\Theta_\ell\bm\Omega^{f}\bm\Pi^{\ell}\mathbf x_t$, $\vartheta_{\ell,n}$ is the $n$th diagonal entry of $\bm\Theta_\ell$, and indices are taken modulo $N$. \rev{As natural pilots, $\bar{\mathbf x}$ is a QPSK sequence across subcarriers for OFDM, so that $\mathbf x_t$ is noise-like, a delay--Doppler impulse for OTFS, so that $\mathbf x_t$ is a train of $K'$ pulses, and a DAFT-domain impulse for AFDM, so that $\mathbf x_t$ is a constant-modulus chirp.} A pilot that is impulsive in time, such as the all-ones OFDM pilot, makes paths with equal delays collinear in mode~1 (cf.~\eqref{eq:ambig}) and must be avoided.

\begin{remark}[Hybrid FIM transceivers]\label{rem:hybrid}
If the RX applies an analog combiner $\mathbf U_{\mathrm R}^{\mathsf H}$ and the TX an analog precoder $\mathbf U_{\mathrm T}$, then $\Hc_p$ becomes $\tilde h_p\mathbf U_{\mathrm R}^{\mathsf H}\mathbf b_{\mathrm R,p}\mathbf b_{\mathrm T,p}^{\mathsf H}\mathbf U_{\mathrm T}$, and~\eqref{eq:rxCP} holds with $\mathbf b_{\mathrm R,p}\leftarrow\mathbf U_{\mathrm R}^{\mathsf H}\mathbf b_{\mathrm R,p}$ and $\mathbf C_{\mathrm p}\leftarrow\mathbf U_{\mathrm T}\mathbf C_{\mathrm p}$. The CP structure is thus preserved, at the price of a smaller mode-2 dimension. This is the special case $\bm\Psi=\mathbf U_{\mathrm R}^{\mathsf H}$ (RX) and $\bm\Psi=\mathbf U_{\mathrm T}^{\mathsf H}$ (TX) of~\eqref{eq:steer_gen}.
\end{remark}

\vspace{-2ex}
\section{Identifiability}\label{sec:ident}

\begin{figure}[t]
\centering
\includegraphics{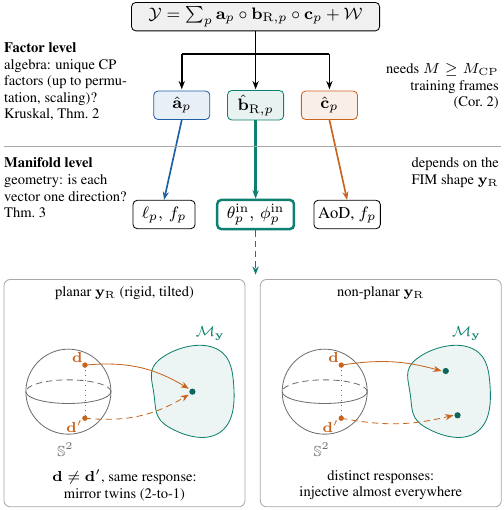}
\caption{\rev{The two levels of identifiability: uniqueness of the CP factors of $\Ycal$ (Theorem~\ref{thm:kruskal}, Corollary~\ref{cor:M}) and recovery of the parameters from each factor, e.g., of the AoA by inverting $\mathbf d\mapsto\mathbf b(\yR,\mathbf d)$, whose image is the manifold $\mathcal M_{\mathbf y}$. A planar shape maps every direction and its mirror twin to the same response (Proposition~\ref{prop:planar}), whereas a non-planar shape separates them almost everywhere (Theorem~\ref{thm:injective}).}}
\vspace{-3ex}
\label{fig:ident}
\end{figure}

\rev{Parameter recovery from~\eqref{eq:rxCP} involves two questions (Fig.~\ref{fig:ident}). The first is algebraic: are the factors $(\mathbf A,\mathbf B_{\mathrm R},\mathbf C)$ uniquely determined by $\Ycal_0\triangleq[\![\mathbf A,\mathbf B_{\mathrm R},\mathbf C]\!]$? The second is geometric: are the physical parameters uniquely determined by the factors? It concerns the parametric maps $(\ell,f)\mapsto\mathbf a(\ell,f)$, $\mathbf d\mapsto\mathbf b(\mathbf y,\mathbf d)$, and $(f,\mathbf d)\mapsto\mathbf c$, and thus the FIM shape. Separation can succeed while interpretation fails, as happens with rigid arrays below.}

\vspace{-2ex}
\subsection{Factor-Level Identifiability}
\begin{theorem}[Kruskal~\cite{Kruskal1977,Sidiropoulos2000CDMA}]\label{thm:kruskal}
If $\krank_{\mathbf A}+\krank_{\mathbf B_{\mathrm R}}+\krank_{\mathbf C}\ge2P+2$, then any $(\hat{\mathbf A},\hat{\mathbf B}_{\mathrm R},\hat{\mathbf C})$ with $[\![\hat{\mathbf A},\hat{\mathbf B}_{\mathrm R},\hat{\mathbf C}]\!]=\Ycal_0$ satisfies $\hat{\mathbf A}=\mathbf A{\bm\Xi}\bm\Delta_1$, $\hat{\mathbf B}_{\mathrm R}=\mathbf B_{\mathrm R}{\bm\Xi}\bm\Delta_2$, and $\hat{\mathbf C}=\mathbf C{\bm\Xi}\bm\Delta_3$, for a permutation matrix ${\bm\Xi}$ and diagonal matrices with $\bm\Delta_1\bm\Delta_2\bm\Delta_3=\mathbf I_P$.
\end{theorem}

The permutation is immaterial, and the scaling is resolved by the parametric structure since the norm and phase of $\mathbf a_p$ and $\mathbf b_{\mathrm R,p}$ are fixed by~\eqref{eq:steer} and~\eqref{eq:ap}, so all scaling is absorbed by $\tilde h_p$. To translate Theorem~\ref{thm:kruskal} into a training requirement, we use the following genericity conditions.

\begin{assumption}\label{ass:krank}
(a) The pairs $(\ell_p,f_p)$ are distinct and the pilot is such that $\krank_{\mathbf A}=\min(N,P)$. (b) $\krank_{\mathbf B_{\mathrm R}}=\min(\NR,P)$. (c) $\krank_{\mathbf C}=\min(M,P)$.
\end{assumption}

Assumption~\ref{ass:krank}(a) states that the time--frequency shifts $\{\bm\Theta_p\bm\Omega^{f_p}\bm\Pi^{\ell_p}\mathbf x_t\}$ are in general linear position. For integer shifts and prime $N$, this holds for almost every $\mathbf x_t$~\cite{Lawrence2005}. 
As noted after~\eqref{eq:ambig}, it fails for time-impulsive pilots when delays coincide. {For the fractional-Doppler model and the natural pilots of Section~\ref{sec:invariance}, we verified it numerically (Section~\ref{sec:sim}).} Assumption~\ref{ass:krank}(b) holds {generically} for distinct directions as long as no two paths are mirror twins in the sense of Proposition~\ref{prop:planar} below. {Regarding~(c), without inter-frame Doppler, $\mathbf C=\mathbf C_{\mathrm p}^{\mathsf T}\mathbf B_{\mathrm T}^{*}\mathbf D_{\tilde h}$ has rank at most $\min(M,\NT,P)$, so that~(c) fails whenever $\min(M,P)>\NT$. With inter-frame Doppler, $\mathbf C=(\mathbf C_{\mathrm p}^{\mathsf T}\mathbf B_{\mathrm T}^{*}\mathbf D_{\tilde h})\odot\mathbf Z$, where $\mathbf Z\triangleq[\mathbf z_1,\ldots,\mathbf z_P]$ is a Vandermonde matrix, and the rank inequality for Hadamard products only yields $\mathrm{rank}(\mathbf C)\le\min\{\NT\min(M,P),M,P\}$. Hence the inter-frame Doppler can raise the rank of $\mathbf C$ beyond $\NT$ when $M>\NT$, acting as a natural diversity mode.}

\begin{corollary}[Minimum training length]\label{cor:M}
Let $P\ge2${, $\NR\ge2$,} and $N\ge P$. Under Assumption~\ref{ass:krank}, the factors of~\eqref{eq:rxCP} are essentially unique if
\vspace{-1ex}
\begin{equation}\label{eq:Mmin}
\vspace{-1ex}
M\ge M_{\mathrm{CP}}\triangleq\max\{2,\,P+2-\min(\NR,P)\}.
\end{equation}
In addition, recovering $\mathbf b_{\mathrm T,p}^{*}$ from $\mathbf c_p$ by LS requires $\mathbf C_{\mathrm p}$ to have full row rank, i.e., $M\ge\NT$. Thus $M\ge\max\{M_{\mathrm{CP}},\NT\}$ frames suffice for the closed-form estimators of Section~\ref{sec:alg}.
\end{corollary}
\begin{IEEEproof}
Substituting Assumption~\ref{ass:krank} into Theorem~\ref{thm:kruskal} gives $\min(M,P)\ge P+2-\min(\NR,P)$. When $\NR\ge P$, this reduces to $M\ge2$; otherwise, it reduces to $M\ge P+2-\NR$, which does not exceed $P$ since $\NR\ge2$.
\end{IEEEproof}

\rev{Corollary~\ref{cor:M} has two notable implications. First, the number of paths may exceed the number of RX elements, e.g., three frames suffice for $\NR=4$ and $P=5$, a regime that subspace methods such as MUSIC~\cite{Schmidt1986}, which require $P<\NR$, cannot handle. Second, the training length is independent of $N$, in contrast with the $N\NT$ frames required by unstructured LS. Indeed, Kruskal's condition can be read as a diversity budget: the pilot provides full delay--Doppler diversity in mode~1 ($\krank_{\mathbf A}=P$), the RX-FIM provides $\min(\NR,P)$ in mode~2, and the frames only need to supply the remainder, $P+2-\min(\NR,P)$.}

\vspace{-2ex}
\subsection{Manifold-Level Identifiability}
Once $\hat{\mathbf b}_{\mathrm R,p}\propto\mathbf b_{\mathrm R,p}$ is available, the AoA follows from inverting $\mathbf d\mapsto\mathbf b(\yR,\mathbf d)$ up to a complex scalar. We say that $\mathbf d\neq\mathbf d'$ are \emph{indistinguishable} for shape $\mathbf y$ if $\mathbf b(\mathbf y,\mathbf d')=e^{\jj\psi}\mathbf b(\mathbf y,\mathbf d)$ for some $\psi\in\mathbb R$. We call a shape \emph{planar} if $\mathbf y\in\mathrm{span}\{\mathbf 1,\mathbf x,\mathbf z\}$, i.e., $y_b=\alpha+\beta x_b+\gamma z_b$. Since $\mathbf 1$, $\mathbf x$, and $\mathbf z$ are linearly independent for $B_x,B_z\ge2$, planarity is equivalent to $\mathrm{rank}[\mathbf 1,\mathbf x,\mathbf y,\mathbf z]=3$, i.e., to the element positions being coplanar. The rigid array ($\mathbf y=\mathbf 0$), a translated array ($\mathbf y=\alpha\mathbf 1$), and a tilted array are all planar.

\begin{proposition}[Mirror ambiguity of planar shapes]\label{prop:planar}
Let $\mathbf y$ be planar, and let $\mathbf n$ be the unit normal of the plane containing $\{\mathbf p_b\}$. Then, for every $\mathbf d\in\mathbb S^2$ with $\mathbf n^{\mathsf T}\mathbf d\neq0$, the mirror direction $\mathbf d'=(\mathbf I-2\mathbf n\mathbf n^{\mathsf T})\mathbf d\ne\mathbf d$ is indistinguishable from $\mathbf d$. For the rigid UPA, $\mathbf n=\mathbf e_y$ and $\mathbf d'$ corresponds to $(\theta,-\phi)$, which always belongs to the angular domain $[0,\pi]\times[-\pi/2,\pi/2]$.
\end{proposition}
\begin{IEEEproof}
Write $\mathbf p_b=\mathbf p_1+(x_b-x_1)\mathbf t_x+(z_b-z_1)\mathbf t_z$ with tangent vectors $\mathbf t_x=[1,\beta,0]^{\mathsf T}$ and $\mathbf t_z=[0,\gamma,1]^{\mathsf T}$. Since $\mathbf n\perp\mathbf t_x,\mathbf t_z$, we have $\mathbf p_b^{\mathsf T}(\mathbf d'-\mathbf d)=\mathbf p_1^{\mathsf T}(\mathbf d'-\mathbf d)$ for all $b$. Hence $\mathbf b(\mathbf y,\mathbf d')=e^{\jj\kappa\mathbf p_1^{\mathsf T}(\mathbf d'-\mathbf d)}\mathbf b(\mathbf y,\mathbf d)$.
\end{IEEEproof}

Proposition~\ref{prop:planar} formalizes the familiar front--back ambiguity of planar arrays, a particular case of the array-manifold ambiguities studied in~\cite{Tan1996ambig,Manikas1998ambig}\footnote{As in~\cite{Ranasinghe2026FIM,MoralesSandoval2026}, the elements are assumed to radiate on both sides of the surface. A ground plane that confines every element to one half-space removes the twins from the angular domain, at the price of halving the field of view.}. Note that the angular domain $\phi\in[-\pi/2,\pi/2]$ of~\cite{MoralesSandoval2026} contains both members of every rigid-array mirror pair, so a rigid RX cannot determine the sign of $\phi^{\mathrm{in}}_p$. This is consistent with the spurious MUSIC peaks reported in~\cite{MoralesSandoval2026} for non-morphing arrays. The next theorem shows that \emph{any} genuine morphing removes the ambiguity.

\begin{theorem}[Non-planar FIMs are almost everywhere injective]\label{thm:injective}
Let $\mathbf y$ be non-planar, and let $\mathcal E(\mathbf y)\subset\mathbb S^2$ be the set of directions that are indistinguishable from at least one other direction. Then $\mathcal E(\mathbf y)$ is contained in a finite union of circles on $\mathbb S^2$, and therefore has zero surface measure. Conversely, if $\mathbf y$ is planar, then $\mathcal E(\mathbf y)$ contains all directions with $\mathbf n^{\mathsf T}\mathbf d\neq0$, which is a set of full measure.
\end{theorem}
\begin{IEEEproof}
See Appendix~\ref{app:injective}.
\end{IEEEproof}

\begin{corollary}[2$\times$2 FIMs]\label{cor:twist}
For $B_x=B_z=2$, a shape is non-planar if and only if its twist $\tau(\mathbf y)\triangleq y_1-y_2-y_3+y_4$ is nonzero.
\end{corollary}
\begin{IEEEproof}
With $\mathbf x=\tfrac{\lambda}{2}[0,1,0,1]^{\mathsf T}$ and $\mathbf z=\tfrac{\lambda}{2}[0,0,1,1]^{\mathsf T}$, we have $\tau(\mathbf 1)=\tau(\mathbf x)=\tau(\mathbf z)=0$. Hence $\mathrm{span}\{\mathbf 1,\mathbf x,\mathbf z\}\subseteq\ker\tau$, and equality holds since both subspaces have dimension $3$ in $\mathbb R^4$.
\end{IEEEproof}

\rev{The proofs of Proposition~\ref{prop:planar} and Theorem~\ref{thm:injective} use the FIM structure only through the element positions and thus extend to general responses~\eqref{eq:steer_gen}, with $\mathcal E(\bm\zeta)$ defined similarly to $\mathcal E(\mathbf y)$.}

\begin{corollary}[Arbitrary discrete structures]\label{cor:general}
Let $\mathbf b(\bm\zeta,\cdot)$ be given by~\eqref{eq:steer_gen} with identical element patterns, $\mathbf g(\mathbf d)=g(\mathbf d)\mathbf 1$ and $g(\mathbf d)\neq0$. (i) If the element positions are coplanar, i.e., $\mathrm{rank}[\mathbf 1,\mathbf Q(\bm\zeta)]\le3$, with unit normal $\mathbf n$, then every $\mathbf d$ with $\mathbf n^{\mathsf T}\mathbf d\neq0$ has an indistinguishable mirror twin, whatever $\bm\Psi(\bm\zeta)$. (ii) If they are not coplanar and $\bm\Psi(\bm\zeta)$ has full column rank, then $\mathcal E(\bm\zeta)$ is contained in a finite union of circles of $\mathbb S^2$.
\end{corollary}
\begin{IEEEproof}
(i) The proof of Proposition~\ref{prop:planar} only uses $\mathbf n^{\mathsf T}\mathbf p_b=\mathrm{const}$, so that $e^{\jj\kappa\mathbf Q\mathbf d'}=e^{\jj\psi}e^{\jj\kappa\mathbf Q\mathbf d}$, and multiplying both sides by $g(\cdot)\bm\Psi/\sqrt B$ preserves proportionality. (ii) Since $\bm\Psi$ is injective, $\mathbf b(\bm\zeta,\mathbf d')\propto\mathbf b(\bm\zeta,\mathbf d)$ if and only if $e^{\jj\kappa\mathbf Q\mathbf d'}\propto e^{\jj\kappa\mathbf Q\mathbf d}$. The proof in Appendix~\ref{app:injective} then applies with $\mathbf Q(\bm\zeta)$ in place of $[\mathbf x,\mathbf y,\mathbf z]$, because it only uses $\mathrm{rank}[\mathbf Q,\mathbf 1]=4$.
\end{IEEEproof}

\rev{Thus, a discrete structure resolves the mirror ambiguity if and only if its elements are not coplanar. Planar rigid arrays and SIMs with planar layers are ambiguous whatever their phase configurations (a linear array even has a whole cone of indistinguishable directions), whereas FIMs with non-planar shapes and movable-antenna arrays with non-coplanar positions are injective almost everywhere. When $\bm\Psi$ is not injective (e.g., fewer ports than elements), part~(i) still applies, whereas part~(ii) must be checked for the specific $\bm\Psi$.}

\rev{\emph{Physical interpretation.} By~\eqref{eq:steer}, the phase at element $b$ is $\kappa(u x_b+v y_b+w z_b)$, so the array observes the direction only through the combinations of $(u,v,w)$ that its geometry exposes. For a planar shape, $y_b=\alpha+\beta x_b+\gamma z_b$, this phase becomes $\kappa[(u+\beta v)x_b+(w+\gamma v)z_b]+\kappa\alpha v$, whose last term is common to all elements and absorbed by $\tilde h_p$. The array then measures only the projection of $\mathbf d$ onto its plane, which, together with $\|\mathbf d\|=1$, defines a line crossing $\mathbb S^2$ at $\mathbf d$ and at its mirror image. A planar array therefore cannot tell whether a wave impinges on its front or back, whereas a non-planar shape exposes a third, independent combination that pins down $(u,v,w)$. The exceptions in Theorem~\ref{thm:injective} are phase-wrapping coincidences of the grating-lobe type.}

The same computation quantifies how strongly a shape separates the twins. Let $\mathbf n$ be the unit normal of a reference plane $y_b=\alpha+\beta x_b+\gamma z_b$, e.g., the least-squares fit to $\mathbf y$, let $n_y$ be its $y$-component, and let $\delta_b$ be the signed distance of element $b$ from the plane. Then the mirror image $\mathbf d'=(\mathbf I-2\mathbf n\mathbf n^{\mathsf T})\mathbf d$ satisfies
\vspace{-1ex}
\begin{equation}\label{eq:twin}
\vspace{-1ex}
\big|\mathbf b^{\mathsf H}(\mathbf y,\mathbf d)\,\mathbf b(\mathbf y,\mathbf d')\big| \!=\! \Big|\tfrac{1}{B}\sum_{b=1}^{B}e^{\jj2\kappa(\mathbf n^{\mathsf T}\mathbf d)\delta_b}\Big| \!\approx\! 1\!-2\kappa^2(\mathbf n^{\mathsf T}\!\mathbf d)^2\sigma_\delta^2,
\end{equation}
\rev{where $\sigma_\delta^2\triangleq\frac1B\sum_b\delta_b^2$, and the approximation uses the zero-mean residuals of the least-squares plane and holds for $\kappa|\mathbf n^{\mathsf T}\mathbf d|\sigma_\delta\ll1$. The twins are thus told apart by the out-of-plane excursion of the elements, measured in wavelengths and weighted by the out-of-plane component of the arrival direction. For a planar shape, taking the shape itself as reference plane gives $\delta_b=0$, so the coherence equals one for every $\mathbf d$, whereas any non-planar shape lowers it away from grazing incidence (Fig.~\ref{fig:fim}(b)). For a 2$\times$2 FIM and its least-squares plane, $\delta_b=\pm n_y\tau(\mathbf y)/4$, and~\eqref{eq:twin} reduces to $|\cos(\kappa(\mathbf n^{\mathsf T}\mathbf d)n_y\tau(\mathbf y)/2)|$, so that the twist directly sets the separation. Beyond shaping the beam, training with a non-planar FIM thus makes the angles identifiable, which is essential for sensing and channel prediction (Section~\ref{sec:commsense}).}

\begin{lemma}[Kronecker-preserving shapes]\label{lem:separable}
If the shape is additively separable, $y_{i,j}=\alpha_i+\beta_j$ for element $(i,j)$ of the $B_x\times B_z$ grid, then
\vspace{-1ex}
\begin{equation}
\vspace{-1ex}
\mathbf b(\mathbf y,\mathbf d)=\big(\mathbf a_z(w)\odot e^{\jj\kappa v\bm\beta}\big)\otimes\big(\mathbf a_x(u)\odot e^{\jj\kappa v\bm\alpha}\big),
\end{equation}
and~\eqref{eq:rxCP} becomes the fourth-order CP model $[\![\mathbf A,\mathbf B_x,\mathbf B_z,\mathbf C]\!]$. Its uniqueness condition, $\krank_{\mathbf A}+\krank_{\mathbf B_x}+\krank_{\mathbf B_z}+\krank_{\mathbf C}\ge2P+3$~\cite{Sidiropoulos2000Nway}, involves only one-dimensional manifolds. For $B_x=B_z=2$, every separable shape has $\tau=0$ and is therefore planar. For $\max(B_x,B_z)\ge3$, non-planar separable shapes exist, e.g., the cylinder $\alpha_i\propto i^2$.
\end{lemma}
\begin{IEEEproof}
The phase of element $(i,j)$ splits as $\kappa(x_iu+\alpha_iv)+\kappa(z_jw+\beta_jv)$, and element $(i,j)$ has index $b=i+B_xj+1$, which gives the Kronecker form. For $2\times2$ grids, $\tau=(\alpha_0+\beta_0)-(\alpha_1+\beta_0)-(\alpha_0+\beta_1)+(\alpha_1+\beta_1)=0$.
\end{IEEEproof}

\rev{Lemma~\ref{lem:separable} exposes a design trade-off for small FIMs: Kronecker-preserving shapes, which allow higher-order CP models and closed-form angle estimation, are planar, and hence ambiguous, for 2$\times$2 arrays, whereas larger FIMs can have both properties. Physically, a separable shape is a surface corrugated independently along $x$ and $z$, so that each axis behaves as a linear array with its own out-of-plane offsets.}

\vspace{-2ex}
\subsection{Communication versus Sensing and Prediction}\label{sec:commsense}
\rev{Mirror twins generate identical channels at the training shape: if $\bR(\yR,\mathbf d')=e^{\jj\psi}\bR(\yR,\mathbf d)$, the phase is absorbed by $\tilde h_p$, and $\Hb$ is unchanged. The ambiguity is therefore \emph{benign for data detection at the training shape}, but harmful for sensing, which requires the AoA itself, and for \emph{channel prediction}, i.e., synthesizing $\Hb(\yT',\yR')$ at a shape different from the training one, as made precise next.}

\begin{proposition}[Predictability under twin errors]\label{prop:prediction}
Let $\yR$ be planar with unit normal $\mathbf n\propto[\beta,-1,\gamma]^{\mathsf T}$, and let $\mathbf d'$ be the mirror twin of $\mathbf d$ with $\mathbf n^{\mathsf T}\mathbf d\neq0$. If $\yR'-\beta\mathbf x-\gamma\mathbf z\in\mathrm{span}\{\mathbf 1\}$, i.e., if the new shape is a translate of the training plane along $y$, then $\bR(\yR',\mathbf d')\propto\bR(\yR',\mathbf d)$ for every such $\mathbf d$. Otherwise, the proportionality fails for every $\mathbf d$ outside a finite union of circles of $\mathbb S^2$.
\end{proposition}
\begin{IEEEproof}
Since $\mathbf d'-\mathbf d=-2(\mathbf n^{\mathsf T}\mathbf d)\mathbf n$, proportionality holds if and only if {$2\kappa(\mathbf n^{\mathsf T}\mathbf d)\,\mathbf n^{\mathsf T}(\mathbf p_b'-\mathbf p_1')\in2\pi\mathbb Z$ for all $b$. This holds for every $\mathbf d$ if $\mathbf p_b'^{\mathsf T}\mathbf n$ is constant over $b$, which, with} $\mathbf p_b'=[x_b,y'_b,z_b]^{\mathsf T}$, reads $\beta x_b-y'_b+\gamma z_b=\mathrm{const}$. {Otherwise, $D_b\triangleq\mathbf n^{\mathsf T}(\mathbf p_b'-\mathbf p_1')\neq0$ for some $b$, and $\mathbf n^{\mathsf T}\mathbf d$ must belong to the finite set $\frac{\lambda}{2D_b}\mathbb Z\cap[-1,1]$, each element of which defines a circle of $\mathbb S^2$.}
\end{IEEEproof}

\rev{Hence, an RX trained with a rigid surface cannot predict the channel at any morphed shape, other than a pure translation, for paths with $v\neq0$, whereas a non-planar training shape removes this limitation (Theorem~\ref{thm:injective}). Indeed, if the estimator returns the twin of a planar training shape, the synthesized response at a new shape $\yR'$ differs from the true one by the element-wise phases $2\kappa(\mathbf n^{\mathsf T}\mathbf d)\delta'_b$, up to a common phase, where $\delta'_b$ is the signed distance of element $b$ of $\yR'$ from the training plane. The error thus grows as the surface morphs away from that plane. Section~\ref{sec:crb} derives a shape-dependent prediction bound.}

\vspace{-1ex}
\section{Tensor-Based Parametric Estimators}\label{sec:alg}
We now exploit~\eqref{eq:rxCP} to estimate $\bm\eta_p\triangleq[\Re\tilde h_p,\Im\tilde h_p,f_p,\theta^{\mathrm{in}}_p,\phi^{\mathrm{in}}_p,\theta^{\mathrm{out}}_p,\phi^{\mathrm{out}}_p]^{\mathsf T}$ and $\ell_p$ for $p=1,\ldots,P$. The number of paths $P$ is assumed known; in practice, it can be obtained from the numerical rank of $\mathbf Y_{(1)}$ by information-theoretic criteria. The procedure, summarized in Algorithm~\ref{alg:main}, has four stages: (i) factor estimation, by SOMP--KRF or by CP-ALS; (ii) parameter extraction; (iii) NLS refinement; and (iv) channel synthesis at any shape.

\vspace{-2ex}
\subsection{Stage 1a: Delay--Doppler Support by SOMP}
All $\NR M$ columns of $\mathbf Y_{(1)}=\mathbf A(\mathbf C\kr\mathbf B_{\mathrm R})^{\mathsf T}+\mathbf W_{(1)}$ lie in the span of the same $P$ delay--Doppler atoms. This is a multiple-measurement-vector sparse recovery problem, which we solve by simultaneous orthogonal matching pursuit (SOMP)~\cite{Tropp2006SOMP} with the dictionary $\mathcal D=\{\mathbf a(\ell,f):\ell\in\{0,\ldots,\ell_{\max}\},\ f\in\mathcal F\}$, where $\mathcal F$ is a uniform grid of step $\delta_f$ covering $[-f_{\max}-2\delta_f,\,f_{\max}+2\delta_f]$. At iteration $i$, with residual $\mathbf R_{i-1}$ ($\mathbf R_0=\mathbf Y_{(1)}$),
\begin{equation}\label{eq:somp}
(\hat\ell_i,\check f_i)=\arg\max_{(\ell,f)}\frac{\|\mathbf a^{\mathsf H}(\ell,f)\mathbf R_{i-1}\|^2}{\|\mathbf a(\ell,f)\|^2}.
\end{equation}
The Doppler is then refined off-grid by a one-dimensional search of the same metric over $f\in[\check f_i-\delta_f,\check f_i+\delta_f]$. The residual is updated as $\mathbf R_i=(\mathbf I-\hat{\mathbf A}_i\hat{\mathbf A}_i^{\dagger})\mathbf Y_{(1)}$ with $\hat{\mathbf A}_i=[\mathbf a(\hat\ell_1,\hat f_1),\ldots,\mathbf a(\hat\ell_i,\hat f_i)]$. After $P$ iterations, two cyclic sweeps re-estimate each {pair $(\hat\ell_p,\hat f_p)$ by maximizing~\eqref{eq:somp}, with $\mathbf a(\ell,f)$ and $\mathbf R_{i-1}$ replaced by their projections onto the orthogonal complement of} the other atoms.

\vspace{-2ex}
\subsection{Stage 1b: Khatri--Rao Factorization}
Given $\hat{\mathbf A}$, the LS estimate of the Khatri--Rao product is $\hat{\mathbf X}=\hat{\mathbf A}^{\dagger}\mathbf Y_{(1)}\approx(\mathbf C\kr\mathbf B_{\mathrm R})^{\mathsf T}$. Its $p$th row is $(\mathbf c_p\otimes\mathbf b_{\mathrm R,p})^{\mathsf T}$, which, reshaped into an $\NR\times M$ matrix $\hat{\mathbf X}_p$, equals the rank-one matrix $\mathbf b_{\mathrm R,p}\mathbf c_p^{\mathsf T}$. The best rank-one approximation $\sigma_1\mathbf u_1\mathbf v_1^{\mathsf H}$ of $\hat{\mathbf X}_p$ gives
\begin{equation}\label{eq:krf}
\hat{\mathbf b}_{\mathrm R,p}=\mathbf u_1,\qquad \hat{\mathbf c}_p=\sigma_1\mathbf v_1^{*}.
\end{equation}
This least-squares Khatri--Rao factorization (KRF)~\cite{Roemer2010LSKRF} is non-iterative and costs one $\NR\times M$ SVD per path.

\vspace{-2ex}
\subsection{Alternative Stage 1: Dictionary-Free CP-ALS}
When the delay--Doppler signatures are not well separated (e.g., equal delays and close Dopplers), SOMP may merge paths, whereas the CP model remains identifiable through the spatial modes (Theorem~\ref{thm:kruskal}). The factors can then be estimated without any dictionary by ALS~\cite{Kolda2009,Comon2009ALS}:
\begin{equation}
\begin{aligned}
\hat{\mathbf A}&\leftarrow\mathbf Y_{(1)}\big[(\hat{\mathbf C}\kr\hat{\mathbf B}_{\mathrm R})^{\mathsf T}\big]^{\dagger},\\
\hat{\mathbf B}_{\mathrm R}&\leftarrow\mathbf Y_{(2)}\big[(\hat{\mathbf C}\kr\hat{\mathbf A})^{\mathsf T}\big]^{\dagger},\\
\hat{\mathbf C}&\leftarrow\mathbf Y_{(3)}\big[(\hat{\mathbf B}_{\mathrm R}\kr\hat{\mathbf A})^{\mathsf T}\big]^{\dagger},
\end{aligned}
\end{equation}
with column normalization of $\hat{\mathbf B}_{\mathrm R}$ after each sweep and several random initializations. The pseudo-inverses are computed through the Gram identity $(\mathbf U\kr\mathbf V)^{\mathsf H}(\mathbf U\kr\mathbf V)=(\mathbf U^{\mathsf H}\mathbf U)\odot(\mathbf V^{\mathsf H}\mathbf V)$. Then $(\hat\ell_p,\hat f_p)$ are obtained by matched filtering each column $\hat{\mathbf a}_p$ against $\mathcal D$ and refining $f$ off-grid. ALS is a block-coordinate descent method and is monotone, but it may stall in swamps, so we use several initializations. Alternatively, the unconstrained CPD of $\Ycal$ can be computed using the nonlinear least-squares (NLS) algorithms in~\cite {Sorber2013optim}, available in Tensorlab~\cite{Tensorlab3}, which update all factors jointly.

\vspace{-2ex}
\subsection{Stage 2: Parameter Extraction}
\emph{AoA.} With $\yR$ known,
\begin{equation}\label{eq:aoa}
(\hat\theta^{\mathrm{in}}_p,\hat\phi^{\mathrm{in}}_p)=\arg\max_{\theta,\phi}\big|\bR^{\mathsf H}(\yR,\theta,\phi)\,\hat{\mathbf b}_{\mathrm R,p}\big|,
\end{equation}
computed on a $1^\circ$ grid followed by a local Nelder--Mead refinement. By Theorem~\ref{thm:injective}, the maximizer is unique for almost every direction if and only if $\yR$ is non-planar.

\emph{AoD with inter-frame Doppler compensation.} From~\eqref{eq:cp}, $\hat{\mathbf c}_p\odot\mathbf z_p^{*}(\hat f_p)\approx\tilde h_p\mathbf C_{\mathrm p}^{\mathsf T}\mathbf b_{\mathrm T,p}^{*}$, so that
\begin{equation}\label{eq:aod}
\begin{aligned}
\hat{\mathbf g}_p&=(\mathbf C_{\mathrm p}^{\mathsf T})^{\dagger}\big(\hat{\mathbf c}_p\odot\mathbf z_p^{*}(\hat f_p)\big),\\
(\hat\theta^{\mathrm{out}}_p,\hat\phi^{\mathrm{out}}_p)&=\arg\max_{\theta,\phi}\big|\bT^{\mathsf T}(\yT,\theta,\phi)\,\hat{\mathbf g}_p\big|.
\end{aligned}
\end{equation}

\emph{Gains.} Given all other parameters, $\tilde{\mathbf h}=[\tilde h_1,\ldots,\tilde h_P]^{\mathsf T}$ follows from linear LS, $\hat{\tilde{\mathbf h}}=\mathbf V^{\dagger}\vecop(\Ycal)$, with $\mathbf V=[\vecop(\mathbf a_p\circ\mathbf b_{\mathrm R,p}\circ(\mathbf C_{\mathrm p}^{\mathsf T}\mathbf b_{\mathrm T,p}^{*}\odot\mathbf z_p))]_{p=1}^{P}$.

\begin{remark}[Coarse and fine Doppler]\label{rem:doppler}
Mode~1 observes $f_p$ over one frame, i.e., with a Rayleigh resolution of one Doppler bin. Mode~3 observes it through $\mathbf z_p$ over $M$ frames, i.e., over an aperture extended by the factor $M\rho$. The inter-frame phase $2\pi f_p\rho$ alone is unambiguous only if $f_{\max}\rho<1/2$. \rev{The intra-frame signature resolves the remaining wrapping ambiguity, as in classical coarse/fine estimation, and Stage~3 combines both sources of information.}
\end{remark}

\vspace{-2ex}
\subsection{Stage 3: Nonlinear Least-Squares Refinement}
With the delays fixed at $\hat\ell_p$, all continuous parameters $\bm\eta=[\bm\eta_1^{\mathsf T},\ldots,\bm\eta_P^{\mathsf T}]^{\mathsf T}\in\mathbb R^{7P}$ are refined by minimizing the ML cost
\begin{equation}\label{eq:nls}
\begin{aligned}
\hat{\bm\eta}&=\arg\min_{\bm\eta}\big\|\vecop(\Ycal)-\bm\mu(\bm\eta)\big\|^2,\\
\bm\mu(\bm\eta)&=\textstyle\sum_{p=1}^{P}\mathbf c_p\otimes\mathbf b_{\mathrm R,p}\otimes\mathbf a_p,
\end{aligned}
\end{equation}
with the Levenberg--Marquardt method, initialized by Stage~2. The Jacobian $\mathbf J=\partial\bm\mu/\partial\bm\eta^{\mathsf T}$ is available in closed form (Appendix~\ref{app:jac}). Note that~\eqref{eq:nls} uses the full multilinear structure: it enforces the coupling of $f_p$ across modes~1 and~3, and constrains the steering vectors to the FIM manifolds.

\rev{Problem~\eqref{eq:nls} is a structured CPD fitting problem: instead of unconstrained factors $\mathbf A$, $\mathbf B_{\mathrm R}$, and $\mathbf C$, it fits their parameterization by $\bm\eta$. Gauss--Newton and Levenberg--Marquardt algorithms are well established for the CPD~\cite{Comon2009ALS,Sorber2013optim}, and the structured data fusion (SDF) framework~\cite{Sorber2015SDF} extends them to factor matrices given by differentiable parameterizations of underlying variables; both are implemented in Tensorlab~\cite{Tensorlab3}. Stage~3 is an instance of SDF whose factor structure is given by~\eqref{eq:ap}, \eqref{eq:steer}, and~\eqref{eq:cp}. We use a dedicated LM implementation with the closed-form Jacobian of Appendix~\ref{app:jac}, whose columns are (sums of) Kronecker products of per-mode vectors and their derivatives.}

\subsection{Stage 4: Channel Synthesis at Any FIM Shape}
The parametric estimate yields the effective channel for any pair of shapes $(\yT',\yR')$:
\begin{equation}\label{eq:synth}
\hat{\Hb}(\yT',\yR')=\sum_{p=1}^{P}\hat{\tilde h}_p\,\bR(\yR',\hat{\mathbf d}^{\mathrm{in}}_p)\,\bT^{\mathsf H}(\yT',\hat{\mathbf d}^{\mathrm{out}}_p)\otimes\Gb(\hat\ell_p,\hat f_p).
\end{equation}
For $(\yT',\yR')=(\yT,\yR)$, this is the CSI needed for detection. For other shapes, it provides the shape-agnostic CSI required by FIM shape design~\cite{An2025FIMMIMO,MoralesSandoval2026}, \rev{without retraining, provided the training shapes are non-planar (Theorem~\ref{thm:injective}, Proposition~\ref{prop:prediction}).}

\vspace{-1ex}
\subsection{Complexity}
Let $L\triangleq N\NR M$ be the number of observations and $|\mathcal D|=(\ell_{\max}+1)|\mathcal F|$. SOMP costs $\mathcal O(P|\mathcal D|L)$ for the correlations plus $\mathcal O(P^2L)$ for the projections. KRF costs $\mathcal O(P^2L+P\NR M\min(\NR,M))$. Each ALS sweep costs $\mathcal O(PL)$ plus three $P\times P$ inversions. The angle searches cost $\mathcal O(G(\NR+\NT))$ per path for a grid of $G$ directions. Each Levenberg--Marquardt iteration costs $\mathcal O(L(7P)^2)$. \rev{For the parameters of Table~\ref{tab:sim}, $L=4096$ and $|\mathcal D|=176$, so all stages involve matrices of at most a few thousand rows, whereas unstructured LS estimation of $\Hb$ requires $N\NT$ frames and inverting an $N\NT\times N\NT$ Gram matrix.}

\begin{algorithm}[t]
\caption{Tensor-based parametric channel estimation}\label{alg:main}
\begin{algorithmic}[1]
\Require $\Ycal$, $P$, $\bar{\mathbf x}$, $\mathbf W$, $\mathbf C_{\mathrm p}$, $\yT$, $\yR$, $\ell_{\max}$, $f_{\max}$
\State \textbf{Stage 1 (SOMP--KRF):} SOMP on $\mathbf Y_{(1)}$ via~\eqref{eq:somp} $\to\{(\hat\ell_p,\hat f_p)\}$, $\hat{\mathbf A}$
\State \hspace{1.2em} KRF of $\hat{\mathbf A}^{\dagger}\mathbf Y_{(1)}$ via~\eqref{eq:krf} $\to\hat{\mathbf B}_{\mathrm R},\hat{\mathbf C}$
\State \hspace{1.2em} \emph{(alternative: CP-ALS on $\Ycal$, then matched filtering of $\hat{\mathbf a}_p$)}
\State \textbf{Stage 2:} AoA via~\eqref{eq:aoa}; AoD via~\eqref{eq:aod}; gains by LS
\State \textbf{Stage 3:} Levenberg--Marquardt on~\eqref{eq:nls} from the Stage-2 estimate
\State \textbf{Stage 4:} synthesize $\hat{\Hb}(\yT',\yR')$ via~\eqref{eq:synth} for any shapes
\end{algorithmic}
\end{algorithm}

\section{Cram\'er--Rao Bounds}\label{sec:crb}

\subsection{Parametric CRB}
Conditioned on correctly detected integer delays, the observation $\vecop(\Ycal)\sim\mathcal{CN}(\bm\mu(\bm\eta),\sigma^2\mathbf I)$ has the Fisher information matrix~\cite{Kay1993}
\begin{equation}\label{eq:fim}
\mathbf F(\bm\eta)=\frac{2}{\sigma^2}\Re\big\{\mathbf J^{\mathsf H}\mathbf J\big\},\qquad \mathbf J=\frac{\partial\bm\mu}{\partial\bm\eta^{\mathsf T}}\in\mathbb C^{L\times7P},
\end{equation}
and $\mathrm{CRB}(\bm\eta)=\mathbf F^{-1}(\bm\eta)$. Unlike the CRB for unconstrained CP factors~\cite{LiuSidiropoulos2001}, $\mathbf F$ is generically nonsingular: the scaling ambiguity of Theorem~\ref{thm:kruskal} is absent from the physical parameterization. Each column of $\mathbf J$ is a sum of at most two rank-one tensors (Appendix~\ref{app:jac}). Hence $\mathbf J^{\mathsf H}\mathbf J$ can be assembled from inner products of the factors via $\langle\mathbf a\circ\mathbf b\circ\mathbf c,\mathbf a'\circ\mathbf b'\circ\mathbf c'\rangle=(\mathbf a^{\mathsf H}\mathbf a')(\mathbf b^{\mathsf H}\mathbf b')(\mathbf c^{\mathsf H}\mathbf c')$. By Proposition~\ref{prop:invariance}, $\mathbf F$ is the same for every waveform that induces the same time-domain pilot.

The FIM shapes enter $\mathbf F$ through the derivatives of the steering vectors, e.g.,
\vspace{-1ex}
\begin{equation}\label{eq:dsteer}
\vspace{-1ex}
\frac{\partial\bR}{\partial\phi^{\mathrm{in}}}=\jj\kappa\big(-\mathbf x_{\mathrm R}\sin\theta\sin\phi+\yR\sin\theta\cos\phi\big)\odot\bR .
\end{equation}
For the rigid array, this derivative vanishes at $\phi=0$ (a direction in the array plane), so $\mathbf F$ is singular and $\phi^{\mathrm{in}}$ is not even locally identifiable. For a non-planar FIM, the derivative at $\phi=0$ equals $\jj\kappa\sin\theta\,\yR\odot\bR$, which does not lie in the span of $\bR$ and $\partial\bR/\partial\theta=\jj\kappa(\mathbf x_{\mathrm R}\cos\theta-\mathbf z_{\mathrm R}\sin\theta)\odot\bR$, because $\yR\notin\mathrm{span}\{\mathbf 1,\mathbf x_{\mathrm R},\mathbf z_{\mathrm R}\}$. Thus the FIM shape governs both global identifiability (Theorem~\ref{thm:injective}) and local accuracy. For angular accuracy, we report the bound on the great-circle error $\psi_p$ between the true and estimated directions, $\mathbb E[\psi_p^2]\gtrsim[\mathrm{CRB}]_{\theta^{\mathrm{in}}_p}+\sin^2\theta^{\mathrm{in}}_p[\mathrm{CRB}]_{\phi^{\mathrm{in}}_p}$, which follows from the local metric of $\mathbb S^2$.

\vspace{-2ex}
\subsection{Channel-Level and Prediction Bounds}
Let $\hat{\Hb}$ be any (locally) unbiased estimator obtained by synthesizing~\eqref{eq:synth} at shapes $(\yT',\yR')$. By the transformation rule of the CRB~\cite{Kay1993},
\begin{equation}\label{eq:crbH}
\begin{aligned}
\mathbb E\|\hat{\Hb}-\Hb\|_F^2&\ge\mathrm{tr}\big(\mathrm{CRB}(\bm\eta)\,\Re\{\mathbf J_{\mathrm H}^{\mathsf H}\mathbf J_{\mathrm H}\}\big),\\
\mathbf J_{\mathrm H}&\triangleq\partial\vecop\big(\Hb(\yT',\yR')\big)/\partial\bm\eta^{\mathsf T} .
\end{aligned}
\end{equation}
\rev{Although $\Hb$ has $N^2\NR\NT$ entries, $\mathbf J_{\mathrm H}^{\mathsf H}\mathbf J_{\mathrm H}$ is cheap to compute: every column of $\mathbf J_{\mathrm H}$ is of the form $\mathbf S\otimes\diag(\mathbf g)\bm\Pi^{\ell}$ in the time domain, where $\langle\mathbf S_1\otimes\mathbf D_1,\mathbf S_2\otimes\mathbf D_2\rangle=\langle\mathbf S_1,\mathbf S_2\rangle\langle\mathbf D_1,\mathbf D_2\rangle$ and $\langle\diag(\mathbf g_1)\bm\Pi^{\ell_1},\diag(\mathbf g_2)\bm\Pi^{\ell_2}\rangle=\delta_{\ell_1\ell_2}\mathbf g_1^{\mathsf H}\mathbf g_2$, and these inner products are invariant under $\mathbf W$. Dividing~\eqref{eq:crbH} by $\|\Hb\|_F^2$ gives the NMSE bound.}

\rev{When $(\yT',\yR')\ne(\yT,\yR)$, \eqref{eq:crbH} is a \emph{shape-dependent prediction bound}: the CRB depends on the training shapes, whereas $\mathbf J_{\mathrm H}$ is evaluated at the target shapes, so the bound captures how training errors propagate to the channel under a different geometry. Being local, it does not account for the mirror-twin errors of planar training shapes (Proposition~\ref{prop:prediction}).}

\section{Numerical Results}\label{sec:sim}

\rev{We now assess the estimators of Section~\ref{sec:alg} against the bounds of Section~\ref{sec:crb} and the state of the art, with the parameters of Table~\ref{tab:sim} unless otherwise stated. The value $f_{\max}=0.43$ corresponds, e.g., to a carrier frequency of 28~GHz, a subcarrier spacing of 30~kHz, and a relative speed of 500~km/h, so that the inter-frame phase $2\pi f_p\rho$ reaches $3$~rad (Section~\ref{sec:training}). Both FIMs are non-planar: the TX FIM has twist $\tau(\yT)=\lambda$ (Corollary~\ref{cor:twist}), and the RX FIM is the saddle of Fig.~\ref{fig:fim}. For $M\ge\NT$, the codes are $\NT$ rows of the $M$-point unitary DFT matrix scaled to unit-norm columns, so that $\mathbf C_{\mathrm p}\mathbf C_{\mathrm p}^{\mathsf H}=(M/\NT)\mathbf I_{\NT}$. Among all codes with unit-norm columns, this choice minimizes the noise amplification $\mathrm{tr}\big((\mathbf C_{\mathrm p}\mathbf C_{\mathrm p}^{\mathsf H})^{-1}\big)\ge\NT^2/M$ of the LS step in~\eqref{eq:aod}, and every departure direction receives the same training energy, whatever the TX shape. Delays are drawn without replacement from $\{0,\ldots,\ell_{\max}\}$, and Dopplers from $\mathcal U[-f_{\max},f_{\max}]$. The SNR is $1/\sigma^2$ (transmit power per sample over noise power per RX element), which, with the gains of Table~\ref{tab:sim}, is also the average receive SNR per element. We report the channel NMSE $\mathbb E\|\hat{\Hb}-\Hb\|_F^2/\|\Hb\|_F^2$ at the training shapes, the Doppler RMSE in bins, and the RMSE of the AoA and AoD errors, together with the bounds of Section~\ref{sec:crb}, after associating estimated and true paths by the permutation that minimizes the total parameter error. As a check of Assumption~\ref{ass:krank}(a) for fractional Dopplers, in $10^4$ random draws of $P=4$ paths with delays uniform in $\{0,\ldots,7\}$ (equal delays allowed), $\mathbf A$ had full column rank for the natural pilots of all three waveforms, with $\sigma_{\min}(\mathbf A)/\sigma_{\max}(\mathbf A)\ge2.6\times10^{-6}$, the smallest values occurring for equal delays and nearly equal Dopplers.}

\rev{\emph{Benchmarks.} (i) \emph{CP-ALS with a per-frame model} reflects the conventional use of the CPD in tensor-based channel estimators~\cite{Zhou2017mmWaveTensor,deAraujo2021JSTSP,Zhang2024ISACtensor}: an unconstrained CPD by ALS, followed by per-factor parameter extraction assuming that the channel is identical in all frames ($z_p=1$, i.e., the Tucker model of Corollary~\ref{cor:tucker}), without NLS refinement. (ii) The \emph{structured CPD (SCPD)} of~\cite{Luo2025AFDMtensor} computes the CPD in closed form from the Vandermonde structure of a rigid uniform array by spatial smoothing and ESPRIT-type shift invariance. We apply the smoothing along the $x$-axis of the RX array with $3\times4$ sub-arrays, solve the $x$- and $z$-shift invariances jointly (the UPA counterpart), recover the remaining factors as in~\cite[eq.~(34)]{Luo2025AFDMtensor}, and extract the parameters with the FIM-aware matched filters of Stage~2 under its per-frame model. (iii) \emph{4D-OMP}, an on-grid compressive-sensing estimator in the spirit of~\cite{Shen2019OTFS,Jiang2025FIM,Yang2026FIM}, runs OMP over a joint delay--Doppler--AoA--AoD dictionary whose atoms are the exact path signatures $\mathbf q_p\otimes\mathbf b_{\mathrm R,p}\otimes\mathbf a_p$ (Appendix~\ref{app:jac}), including the FIM shapes and the inter-frame Doppler, on grids with steps of $0.1$ Doppler bins and $10^\circ$ in $\theta$ and $\phi$, i.e., with $1.1\times10^7$ atoms. (iv) \emph{MUSIC} with the FIM-aware RX manifold~\cite{Schmidt1986,MoralesSandoval2026} uses the $NM$ columns of $\mathbf Y_{(2)}$ as snapshots and estimates only the AoAs.}

\begin{table}[t]
\centering
\caption{Simulation Parameters (Unless Otherwise Stated)}
\label{tab:sim}
\begin{tabular}{@{}ll@{}}
\toprule
Parameter & Value\\
\midrule
Waveform & AFDM, $c_1=3/(2N)$, $c_2=0$\\
Block and prefix lengths & $N=64$, $\Ncp=8$ ($\rho=1.125$)\\
Paths, maximum delay & $P=4$, $\ell_{\max}=7$\\
Maximum Doppler & $f_{\max}=0.43$ (500~km/h at 28~GHz, 30~kHz)\\
TX FIM & $2\times2$, $\yT=\frac{\lambda}{4}[1,-1,-1,1]^{\mathsf T}$ ($\tau(\yT)=\lambda$)\\
RX FIM & $4\times4$ saddle of Fig.~\ref{fig:fim}, $A=\lambda/4$\\
Training & $M=4$ frames, $\mathbf C_{\mathrm p}=\mathbf F_4$\\
Angles (AoA and AoD) & $\theta\sim\mathcal U[30^\circ,150^\circ]$, $\phi\sim\mathcal U[-60^\circ,60^\circ]$\\
Gains & $\tilde h_p=\sqrt{\NT\NR/P}\,e^{\jj\varphi_p}$, $\varphi_p\sim\mathcal U[0,2\pi)$\\
SOMP and angle grids & $\delta_f=0.05$; $1^\circ$\\
CP-ALS & 5 random initializations, $\le500$ sweeps\\
Monte Carlo trials & \rev{500 (Fig.~\ref{fig:snr}), 300 (Figs.~\ref{fig:wf} and~\ref{fig:struct}),}\\
 & \rev{3000 (Fig.~\ref{fig:frames}(a)--(b)), $2\times10^4$ (Fig.~\ref{fig:frames}(c))}\\
\bottomrule
\end{tabular}
\vspace{-3ex}
\end{table}

\begin{figure*}[t]
\centering
\includegraphics[width=\textwidth]{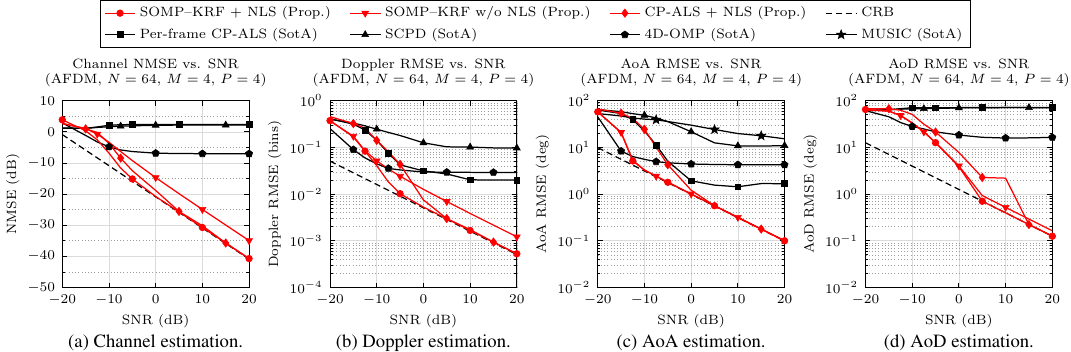}
\vspace{-3ex}
\caption{{Accuracy versus SNR (AFDM, Table~\ref{tab:sim}): (a) channel NMSE at the training shapes, (b) Doppler RMSE, (c) AoA and (d) AoD great-circle RMSE. \rev{Proposed: SOMP--KRF before (Stages~1--2) and after NLS, and CP-ALS + NLS. Baselines: per-frame CP-ALS, SCPD, 4D-OMP, and MUSIC (AoA only).}}}
\label{fig:snr}
\vspace{-2ex}
\end{figure*}

\begin{figure}[t]
\centering
\includegraphics[width=\columnwidth]{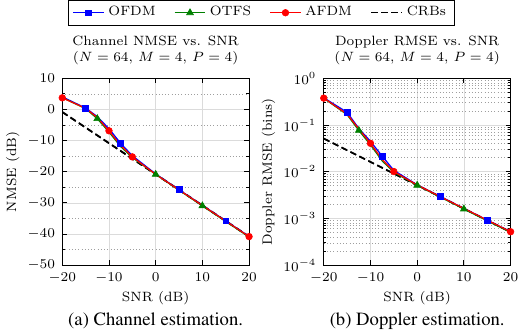}
\vspace{-3ex}
\caption{{Waveform invariance: SOMP--KRF + NLS with the natural pilots of OFDM, OTFS, and AFDM, and the corresponding CRBs (dashed).}}
\vspace{-3ex}
\label{fig:wf}
\end{figure}

\begin{figure*}[t]
\centering
\includegraphics[width=\textwidth]{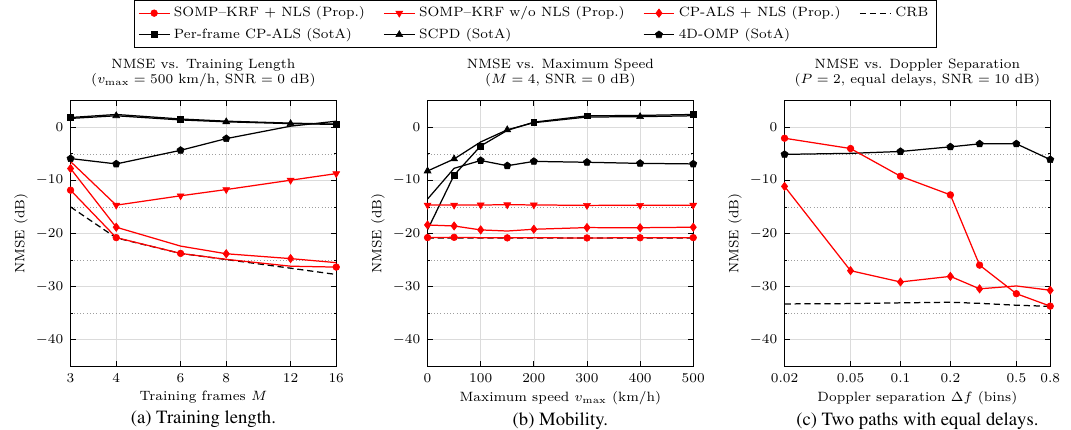}
\vspace{-3ex}
\caption{{Channel NMSE versus (a) the number of training frames $M$ and (b) the maximum speed $v_{\max}$, with $f_{\max}=0.43\,v_{\max}/(500~\text{km/h})$, at $\mathrm{SNR}=0$~dB, and (c) versus the Doppler separation of $P=2$ paths with equal delays at $\mathrm{SNR}=10$~dB.}}
\vspace{-2ex}
\label{fig:frames}
\end{figure*}

\begin{figure*}[t]
\centering
\includegraphics[width=\textwidth]{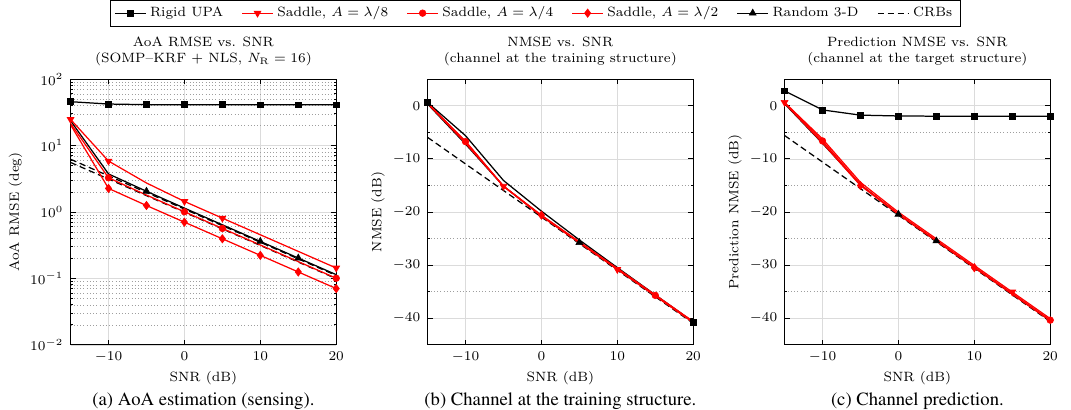}
\vspace{-3ex}
\caption{\rev{Effect of the RX training structure (SOMP--KRF + NLS; dashed: CRBs for the saddle with $A=\lambda/4$ and, in (a), the random 3-D positions): (a) AoA RMSE, (b) NMSE at the training structure, and (c) NMSE of the channel predicted at a target structure with every RX element displaced along $y$ by a fixed, independent $\mathcal U[-\lambda/2,\lambda/2]$ amount.}}
\vspace{-4ex}
\label{fig:struct}
\end{figure*}

\vspace{-2ex}
\subsection{Accuracy Versus SNR}
\rev{Fig.~\ref{fig:snr} shows that, after the NLS refinement, SOMP--KRF attains the channel-level, Doppler, and AoA bounds from $\mathrm{SNR}=0$~dB onward, within $0.2$~dB in NMSE and $5\%$ in RMSE, and is within $0.8$~dB of the channel-level bound at $-5$~dB. It attains the AoD bound from $5$~dB onward, whereas at $0$~dB its AoD RMSE is still three times the bound. Below about $-10$~dB, Stage~1a support detection breaks down. The closed-form Stages~1--2 already essentially attain the AoA bound, but their NMSE is $6$~dB above the bound, because Stage~2 compensates $\mathbf z_p$ with the intra-frame Doppler estimate, whose error grows with the frame index and propagates to the AoDs and gains (Remark~\ref{rem:doppler}). The NLS step, which couples modes~1 and~3, reduces the Doppler RMSE by a factor of $2.3$ and removes this gap. CP-ALS + NLS is within $0.7$~dB of the channel-level bound from $5$~dB onward and attains all parameter bounds from $15$~dB. At $5$ and $10$~dB, a few ALS stalls still inflate its AoD RMSE, and at lower SNR, its random initialization is less accurate than that of SOMP, which exploits the delay--Doppler dictionary.}

\rev{All baselines saturate. The per-frame CP-ALS estimates the AoAs and Dopplers reasonably well, but it decodes the AoDs from $\hat{\mathbf c}_p$ without removing the inter-frame rotation $\mathbf z_p$, which reaches $3$~rad per frame, so that its AoD errors are of the order of $70^\circ$ and its NMSE never falls below $+1$~dB. SCPD suffers from the same AoD failure, and its shift-invariance step assumes a Vandermonde RX array, which the saddle FIM breaks, leaving an AoA floor of about $10^\circ$. Although the 4D-OMP dictionary is exact up to the grid, its NMSE saturates at $-7$~dB, with AoA and AoD errors of $4^\circ$ and $16^\circ$ set by the grid. MUSIC needs the paths to be resolved by the $4\times4$ aperture, whose Rayleigh resolution is about $30^\circ$, so that its AoA error decreases only slowly ($15^\circ$ at $20$~dB). In contrast, the tensor estimators separate the paths in the delay--Doppler domain, regardless of their angular separation.}

\rev{\emph{Run time.} With one core per realization on an Apple M4 Pro (eleven in parallel), the average run times per realization at $10$~dB are $24$~ms for SOMP--KRF + NLS (all stages), $85$~ms for CP-ALS + NLS (five initializations), $73$~ms for the per-frame CP-ALS, $9$~ms for SCPD, $8$~ms for MUSIC, and $338$~ms for 4D-OMP. Among the estimators that recover all parameters, SOMP--KRF + NLS is thus the most accurate (with CP-ALS + NLS at high SNR) and, after SCPD, the fastest.}

\vspace{-2ex}
\subsection{Waveform Invariance}
\rev{Fig.~\ref{fig:wf} compares OFDM, OTFS ($K=K'=8$), and AFDM, each with its natural pilot (Section~\ref{sec:invariance}). All three time-domain pilots span the whole block, so their energy distributions over time, which govern the Doppler information, are nearly the same, and the three CRBs differ by less than $0.2$~dB. Consistently with Proposition~\ref{prop:invariance}, the three estimators attain their bounds within $0.1$~dB from $0$~dB onward and differ only in the threshold region, where OTFS is about $1$~dB better than OFDM at $-10$~dB. In this setting, the waveform is thus immaterial for channel estimation and can be chosen on other grounds, such as data detection or sensing.}

\vspace{-2ex}
\subsection{Training Length, Mobility, and Path Separation}
\vspace{-1ex}
\rev{Fig.~\ref{fig:frames}(a) confirms Corollary~\ref{cor:M}. Kruskal's condition already holds for $M\ge2$, but the AoD extraction of Stage~2 requires $M\ge\NT=4$. With $M=3$, SOMP--KRF + NLS remains $3.2$~dB above the bound, and with $M=2$ (not shown), the CRB itself exceeds $25$~dB, i.e., the AoDs of the $2\times2$ TX FIM are practically unidentifiable from two code projections. For $M\ge4$, the bound decreases with $M$, SOMP--KRF + NLS is within $0.4$~dB of it up to $M=12$ and within $1.4$~dB at $M=16$, and CP-ALS + NLS is within $1.1$--$2.2$~dB, owing to occasional ALS stalls at this SNR. The Stage-2 estimate deteriorates as $M$ grows beyond $\NT$, because the coarse Doppler error is multiplied by the frame index in $\mathbf z_p$ (Remark~\ref{rem:doppler}), and the NLS refinement exploits precisely this sensitivity, so the gap between the Stage-2 and NLS curves widens with $M$. The baselines do not benefit from longer training, since the neglected inter-frame rotation and the Doppler grid error of 4D-OMP are likewise amplified by the frame index.}

\rev{Fig.~\ref{fig:frames}(b) varies the maximum speed. Without mobility, the per-frame CP-ALS attains $-19.3$~dB, $1.5$~dB above the bound. However, it already loses $10$~dB at $50$~km/h, where the inter-frame phase is at most $0.3$~rad per frame, and its NMSE exceeds $-1$~dB from $150$~km/h onward. In contrast, the proposed estimators and the CRB are insensitive to the speed, and SOMP--KRF + NLS remains within $0.1$~dB of the bound up to $500$~km/h. At high mobility, modeling the inter-frame Doppler is therefore not optional.}

\rev{Fig.~\ref{fig:frames}(c) considers two paths with equal delays, whose delay--Doppler signatures become collinear as their Doppler separation $\Delta f$ decreases (cf.~\eqref{eq:ambig}). The CRB is almost independent of $\Delta f$, since the paths remain separated in the spatial modes. SOMP, which separates the paths only through mode~1, merges them for $\Delta f\le0.2$~bins, i.e., well below the Rayleigh resolution of one bin, and SOMP--KRF + NLS then converges to a wrong solution. It is still $7.2$ and $2.2$~dB above the bound at $\Delta f=0.3$ and $0.5$, respectively, and attains it at $\Delta f=0.8$. In contrast, CP-ALS + NLS resolves the paths down to $\Delta f=0.05$~bins, within $2.7$--$6.2$~dB of the bound, as anticipated for the dictionary-free Stage~1 of Section~\ref{sec:alg}; its residual gap stems from rare ALS stalls. The NMSE of 4D-OMP remains between $-6.1$-$-3.1$~dB, limited by its grid.}

\vspace{-2ex}
\subsection{Identifiability, Sensing, and Prediction for Other Structures}
\rev{Fig.~\ref{fig:struct} illustrates Section~\ref{sec:ident} for several RX training structures, with the TX FIM unchanged. In Fig.~\ref{fig:struct}(a), the AoA RMSE of the rigid UPA saturates at $41^\circ$: since a direction and its mirror twin $(\theta,-\phi)$ fit the data equally well (Proposition~\ref{prop:planar}), the estimator returns the twin for roughly half of the paths. All non-planar structures attain the AoA CRB from $0$~dB onward, within $4\%$, and the deeper the saddle, the lower the bound (cf.~\eqref{eq:twin} and~\eqref{eq:dsteer}). The random 3-D array (16 elements drawn uniformly in $[0,1.5\lambda]\times[-\lambda/4,\lambda/4]\times[0,1.5\lambda]$, i.e., in the bounding box of the saddle with $A=\lambda/4$, as for a movable-antenna array), an arbitrary structure covered by Corollary~\ref{cor:general}, behaves like the FIMs. In Fig.~\ref{fig:struct}(b), all structures, including the rigid UPA, are within $0.7$~dB of the channel bound at the training structure from $5$~dB onward, i.e., the mirror ambiguity is benign for detection. However, in Fig.~\ref{fig:struct}(c), the channel predicted from rigid-array training at the displaced structure has an NMSE floor of $-2$~dB (Proposition~\ref{prop:prediction}), whereas the non-planar structures attain the prediction bound~\eqref{eq:crbH} within $0.4$~dB from $0$~dB onward. Training with a non-planar structure thus provides shape-agnostic CSI for FIM shape design and sensing at no detection cost.}

\vspace{-2ex}
\section{Conclusion}\label{sec:concl}
\vspace{-.5ex}
\rev{We have developed a unified tensor framework for parametric channel estimation in FIM-aided DD MIMO systems. The FIM-parameterized DD channel is an exact rank-$P$ CP tensor, and Kronecker-structured training turns the received pilots into a third-order CP model in which the delay--Doppler factor is the only waveform-dependent quantity, so that OFDM, OTFS, and AFDM share the same estimators and bounds, and Kruskal's condition yields a training length independent of $N$. The inter-frame Doppler progression must be modeled at practical mobility, but it also provides a fine Doppler measurement and an additional source of diversity. At the manifold level, every planar structure, including the rigid array, has a mirror ambiguity that is harmless for data detection at the training shape but rules out sensing and channel prediction at other shapes, whereas any structure with non-coplanar elements, such as a non-planar FIM, resolves it. The proposed SOMP--KRF + NLS estimator attains the CRB from moderate SNR and with any non-planar structure, whereas per-frame tensor, structured-CPD, compressive-sensing, and subspace baselines saturate. Future work includes designing training shapes, e.g., minimizing the twin coherence~\eqref{eq:twin} or the prediction CRB; combining delay--Doppler and morphing-based diversity~\cite{Romano2026FIM}; developing semi-blind receivers; and modeling fractional delays and beam squint, near-field effects, mutual coupling, and continuous-aperture models.% and a formal proof of Assumption~\ref{ass:krank}(a) for fractional Dopplers.}
}

\vspace{-1ex}
\appendices

\section{Proof of Theorem~\ref{thm:injective}}\label{app:injective}
\vspace{-1ex}
Let $\mathbf Q\triangleq[\mathbf x,\mathbf y,\mathbf z]\in\mathbb R^{B\times3}$ and $\tilde{\mathbf Q}\triangleq[\mathbf Q,\mathbf 1]$. Since $\mathbf 1$, $\mathbf x$, and $\mathbf z$ are linearly independent and $\mathbf y\notin\mathrm{span}\{\mathbf 1,\mathbf x,\mathbf z\}$, $\tilde{\mathbf Q}$ has full column rank $4$.

Suppose that $\mathbf d$ and $\mathbf d'=\mathbf d+\bm\Delta$, $\bm\Delta\neq\mathbf 0$, are indistinguishable. By~\eqref{eq:steer}, this holds if and only if $\kappa\mathbf Q\bm\Delta=\psi\mathbf 1+2\pi{\mathbf k}$ for some $\psi\in\mathbb R$ and ${\mathbf k}\in\mathbb Z^B$. Replacing ${\mathbf k}$ by ${\mathbf k+k'\mathbf 1}$, ${k'}\in\mathbb Z$, we may take $\psi\in[0,2\pi)$. Dividing by $\kappa$ gives
\begin{equation}
\tilde{\mathbf Q}\bm\xi=\lambda{\mathbf k},\qquad \bm\xi\triangleq[\bm\Delta^{\mathsf T},-\psi/\kappa]^{\mathsf T}.
\end{equation}
Since $\tilde{\mathbf Q}$ has full column rank, $\bm\xi$ is uniquely determined by ${\mathbf k}$. Moreover, $\|\bm\Delta\|\le2$ and $|\psi/\kappa|<\lambda$, so $\|\lambda{\mathbf k}\|=\|\tilde{\mathbf Q}\bm\xi\|\le\|\tilde{\mathbf Q}\|_2\sqrt{4+\lambda^2}$. Hence ${\mathbf k}$ belongs to the finite set of integer vectors in a ball, and $\bm\Delta$ belongs to a finite set $\mathcal T$. For a fixed $\bm\Delta\in\mathcal T\setminus\{\mathbf 0\}$, the directions $\mathbf d$ with $\|\mathbf d\|=\|\mathbf d+\bm\Delta\|=1$ satisfy $2\mathbf d^{\mathsf T}\bm\Delta+\|\bm\Delta\|^2=0$. They thus lie on the intersection of $\mathbb S^2$ with a plane, which is a circle or empty. Therefore, $\mathcal E(\mathbf y)$ is contained in a finite union of circles and has zero surface measure.

For the converse, if $\mathbf y$ is planar, Proposition~\ref{prop:planar} shows that every $\mathbf d$ with $\mathbf n^{\mathsf T}\mathbf d\ne0$ has a distinct indistinguishable twin. The complement of this set is the great circle $\{\mathbf d:\mathbf n^{\mathsf T}\mathbf d=0\}$, which has zero measure. \hfill$\blacksquare$

\vspace{-2ex}
\section{Jacobian of the Observation Model}\label{app:jac}
Let $\mathbf q_p\triangleq(\mathbf C_{\mathrm p}^{\mathsf T}\mathbf b_{\mathrm T,p}^{*})\odot\mathbf z_p$, so that $\mathbf c_p=\tilde h_p\mathbf q_p$ and $\bm\mu=\sum_p\tilde h_p\,\mathbf q_p\otimes\mathbf b_{\mathrm R,p}\otimes\mathbf a_p$. Further, let $\mathbf m\triangleq[0,1,\ldots,M-1]^{\mathsf T}$ and $\mathbf D_N\triangleq\diag(\jj2\pi n/N)_{n=0}^{N-1}$. Differentiating with respect to the real parameters in $\bm\eta$ (see~\cite{Hjorungnes2011} for the complex-valued calculus), the seven Jacobian columns associated with path $p$ are
\begin{align*}
\frac{\partial\bm\mu}{\partial\Re\tilde h_p}&=-\jj\frac{\partial\bm\mu}{\partial\Im\tilde h_p}=\mathbf q_p\otimes\mathbf b_{\mathrm R,p}\otimes\mathbf a_p,\\
\frac{\partial\bm\mu}{\partial f_p}&=\tilde h_p\big(\mathbf q_p\otimes\mathbf b_{\mathrm R,p}\otimes\dot{\mathbf a}_p\\&\qquad+(\jj2\pi\rho\,\mathbf m\odot\mathbf q_p)\otimes\mathbf b_{\mathrm R,p}\otimes\mathbf a_p\big),\\
\frac{\partial\bm\mu}{\partial\vartheta^{\mathrm{in}}_p}&=\tilde h_p\,\mathbf q_p\otimes\frac{\partial\mathbf b_{\mathrm R,p}}{\partial\vartheta^{\mathrm{in}}_p}\otimes\mathbf a_p,\qquad \vartheta\in\{\theta,\phi\},\\
\frac{\partial\bm\mu}{\partial\vartheta^{\mathrm{out}}_p}&=\tilde h_p\Big(\big(\mathbf C_{\mathrm p}^{\mathsf T}\tfrac{\partial\mathbf b_{\mathrm T,p}^{*}}{\partial\vartheta^{\mathrm{out}}_p}\big)\odot\mathbf z_p\Big)\otimes\mathbf b_{\mathrm R,p}\otimes\mathbf a_p,
\end{align*}
where $\dot{\mathbf a}_p=\mathbf W\bm\Theta_p\mathbf D_N\bm\Omega^{f_p}\bm\Pi^{\ell_p}\mathbf x_t$, the azimuth derivative is given in~\eqref{eq:dsteer}, and
\begin{equation*}
\frac{\partial\mathbf b}{\partial\theta}=\jj\kappa\big(\mathbf x\cos\theta\cos\phi+\mathbf y\cos\theta\sin\phi-\mathbf z\sin\theta\big)\odot\mathbf b .
\end{equation*}
The columns of $\mathbf J_{\mathrm H}$ in~\eqref{eq:crbH} follow analogously, with $\Hc_p\otimes\mathbf G_p$ replacing $\mathbf q_p\otimes\mathbf b_{\mathrm R,p}\otimes\mathbf a_p$ and $\bm\Omega^{f_p}$ differentiated as $\mathbf D_N\bm\Omega^{f_p}$. The inter-frame term does not appear in $\mathbf J_{\mathrm H}$, because $\Hb$ refers to the first frame.

\renewcommand\baselinestretch{.89}



\begin{thebibliography}{10}
\providecommand{\url}[1]{#1}
\csname url@samestyle\endcsname
\providecommand{\newblock}{\relax}
\providecommand{\bibinfo}[2]{#2}
\providecommand{\BIBentrySTDinterwordspacing}{\spaceskip=0pt\relax}
\providecommand{\BIBentryALTinterwordstretchfactor}{4}
\providecommand{\BIBentryALTinterwordspacing}{\spaceskip=\fontdimen2\font plus
\BIBentryALTinterwordstretchfactor\fontdimen3\font minus
  \fontdimen4\font\relax}
\providecommand{\BIBforeignlanguage}[2]{{%
\expandafter\ifx\csname l@#1\endcsname\relax
\typeout{** WARNING: IEEEtran.bst: No hyphenation pattern has been}%
\typeout{** loaded for the language `#1'. Using the pattern for}%
\typeout{** the default language instead.}%
\else
\language=\csname l@#1\endcsname
\fi
#2}}
\providecommand{\BIBdecl}{\relax}
\BIBdecl

\bibitem{Giordani2020}
M.~Giordani, M.~Polese, M.~Mezzavilla, S.~Rangan, and M.~Zorzi, ``Toward {6G}
  networks: Use cases and technologies,'' \emph{IEEE Commun. Mag.}, vol.~58,
  no.~3, pp. 55--61, 2020.

\bibitem{Bliss2013}
D.~W. Bliss and S.~Govindasamy, \emph{Adaptive Wireless Communications: {MIMO}
  Channels and Networks}.\hskip 1em plus 0.5em minus 0.4em\relax Cambridge
  Univ. Press, 2013.

\bibitem{Hadani2017}
R.~Hadani \emph{et~al.}, ``Orthogonal time frequency space modulation,'' in
  \emph{Proc. IEEE Wireless Commun. Netw. Conf. (WCNC)}, 2017.

\bibitem{Bemani2023}
A.~Bemani, N.~Ksairi, and M.~Kountouris, ``Affine frequency division
  multiplexing for next generation wireless communications,'' \emph{IEEE Trans.
  Wireless Commun.}, vol.~22, no.~11, pp. 8214--8229, 2023.

\bibitem{Liu2022ISAC}
F.~Liu \emph{et~al.}, ``Integrated sensing and communications: Toward
  dual-functional wireless networks for {6G} and beyond,'' \emph{IEEE J. Sel.
  Areas Commun.}, vol.~40, no.~6, pp. 1728--1767, 2022.

\bibitem{Rou2024SPM}
H.~S. Rou \emph{et~al.}, ``{From orthogonal time-frequency space to affine
  frequency-division multiplexing: A comparative study of next-generation
  waveforms for integrated sensing and communications in doubly dispersive
  channels},'' \emph{IEEE Signal Process. Mag.}, vol.~41, no.~5, 2024.

\bibitem{An2024SIM}
J.~An \emph{et~al.}, ``Stacked intelligent metasurface-aided {MIMO} transceiver
  design,'' \emph{IEEE Wireless Commun.}, vol.~31, no.~4, pp. 123--131, 2024.

\bibitem{Bai2022Nature}
Y.~Bai \emph{et~al.}, ``{A dynamically reprogrammable surface with
  self-evolving shape morphing},'' \emph{Nature}, vol. 609, no. 7928, pp.
  701--708, 2022.

\bibitem{An2025FIMMISO}
J.~An \emph{et~al.}, ``Flexible intelligent metasurfaces for downlink multiuser
  {MISO} communications,'' \emph{IEEE Trans. Wireless Commun.}, vol.~24, no.~4,
  pp. 2940--2955, 2025.

\bibitem{An2025FIMMIMO}
------, ``Flexible intelligent metasurfaces for enhancing {MIMO}
  communications,'' \emph{IEEE Trans. Commun.}, vol.~73, no.~9, pp. 7349--7365,
  2025.

\bibitem{Teng2025FIMsensing}
Z.~Teng, J.~An, L.~Gan, N.~Al-Dhahir, and Z.~Han, ``{Flexible intelligent
  metasurface for enhancing multi-target wireless sensing},'' \emph{IEEE Trans.
  Veh. Technol.}, vol.~74, no.~12, pp. 19\,825--19\,830, 2025.

\bibitem{Zhang2026FIMCRB}
Q.~Zhang, Y.~Zhao, J.~An, Z.~Dong, Y.~L. Guan, J.~Liu, and C.~Yuen,
  ``{Cram{\'e}r--{R}ao bound minimization for flexible intelligent
  metasurface-enabled {ISAC} systems},'' 2026, arXiv:2601.16455.

\bibitem{MoralesSandoval2026}
I.~A. {Morales Sandoval} \emph{et~al.}, ``Bistatic integrated sensing and
  communications with flexible intelligent metasurfaces,'' 2026,
  arXiv:2607.29137.

\bibitem{Ranasinghe2026FIM}
K.~R.~R. Ranasinghe, J.~An \emph{et~al.}, ``{Flexible intelligent metasurfaces
  in high-mobility {MIMO} integrated sensing and communications},'' \emph{IEEE
  Trans. Wireless Commun.}, vol.~25, pp. 13\,319--13\,335, 2026.

\bibitem{RanasingheSIMISAC2025ASILOMAR}
K.~R. Rayan~Ranasinghe \emph{et~al.}, ``Parametrized stacked intelligent
  metasurfaces for bistatic integrated sensing and communications,'' in
  \emph{2025 59th Asilomar Conference on Signals, Systems, and Computers},
  2025, pp. 29--34.

\bibitem{Ranasinghe2025MetaDD}
K.~R.~R. Ranasinghe \emph{et~al.}, ``{Metasurfaces-integrated doubly-dispersive
  {MIMO}: Channel modeling and optimization},'' in \emph{Reconfigurable
  Intelligent Surfaces for Wireless Communications: Modeling, Architectures,
  and Applications}, G.~C. Alexandropoulos, A.~Zappone, N.~Shlezinger, M.~{Di
  Renzo}, and Y.~C. Eldar, Eds.\hskip 1em plus 0.5em minus 0.4em\relax
  Singapore: Springer, 2026, pp. 449--489.

\bibitem{Ranasinghe2025SIMDD}
K.~R.~R. Ranasinghe, I.~A. {Morales Sandoval}, H.~S. Rou, G.~T.~F. de~Abreu,
  and G.~C. Alexandropoulos, ``{Doubly-dispersive {MIMO} channels with stacked
  intelligent metasurfaces: Modeling, parametrization, and receiver design},''
  \emph{IEEE Trans. Wireless Commun.}, vol.~25, pp. 3801--3817, 2026.

\bibitem{Raviteja2019}
P.~Raviteja, K.~T. Phan, and Y.~Hong, ``Embedded pilot-aided channel estimation
  for {OTFS} in delay--{D}oppler channels,'' \emph{IEEE Trans. Veh. Technol.},
  vol.~68, no.~5, pp. 4906--4917, 2019.

\bibitem{Shen2019OTFS}
W.~Shen, L.~Dai, J.~An, P.~Fan, and R.~W. Heath, ``Channel estimation for
  orthogonal time frequency space ({OTFS}) massive {MIMO},'' \emph{IEEE Trans.
  Signal Process.}, vol.~67, no.~16, pp. 4204--4217, 2019.

\bibitem{RanasingheJCDE2025TWC}
K.~R.~R. Ranasinghe \emph{et~al.}, ``Joint channel, data, and radar parameter
  estimation for afdm systems in doubly-dispersive channels,'' \emph{IEEE
  Transactions on Wireless Communications}, vol.~24, no.~2, 2025.

\bibitem{Yang2026FIM}
S.~Yang \emph{et~al.}, ``Flexible intelligent metasurface-aided wireless
  communications: Architecture and performance,'' \emph{IEEE Trans. Wireless
  Commun.}, vol.~25, pp. 6823--6836, 2026.

\bibitem{Jiang2025FIM}
J.~Jiang \emph{et~al.}, ``{Enhanced channel estimation for flexible intelligent
  metasurface-aided communication systems},'' \emph{IEEE Trans. Veh. Technol.},
  vol.~75, no.~6, pp. 11\,698--11\,703, 2026.

\bibitem{Xiao2026FIM}
J.~Xiao, J.~Wang, Q.~Cui, Y.~Yang, X.~Li, D.~Niyato, and C.~Yuen, ``Channel
  estimation for flexible intelligent metasurfaces: From model-based approaches
  to neural operators,'' \emph{IEEE Trans. Wireless Commun.}, vol.~25, pp.
  10\,684--10\,701, 2026.

\bibitem{Romano2026FIM}
V.~L. Romano, A.~L.~F. de~Almeida, and D.~C. Ara{\'u}jo, ``Channel estimation
  for flexible intelligent metasurface aided {MIMO} communications,'' 2026,
  arXiv:2605.29227.

\bibitem{Harshman1970}
R.~A. Harshman, ``Foundations of the {PARAFAC} procedure: Models and conditions
  for an ``explanatory'' multimodal factor analysis,'' \emph{UCLA Working
  Papers in Phonetics}, vol.~16, pp. 1--84, 1970.

\bibitem{Kolda2009}
T.~G. Kolda and B.~W. Bader, ``Tensor decompositions and applications,''
  \emph{SIAM Rev.}, vol.~51, no.~3, pp. 455--500, 2009.

\bibitem{Sidiropoulos2017}
N.~D. Sidiropoulos \emph{et~al.}, ``Tensor decomposition for signal processing
  and machine learning,'' \emph{IEEE Trans. Signal Process.}, vol.~65, no.~13,
  pp. 3551--3582, 2017.

\bibitem{Kruskal1977}
J.~B. Kruskal, ``Three-way arrays: Rank and uniqueness of trilinear
  decompositions, with application to arithmetic complexity and statistics,''
  \emph{Linear Algebra Appl.}, vol.~18, no.~2, pp. 95--138, 1977.

\bibitem{Sidiropoulos2000Nway}
N.~D. Sidiropoulos and R.~Bro, ``On the uniqueness of multilinear decomposition
  of {N}-way arrays,'' \emph{J. Chemometrics}, vol.~14, no.~3, pp. 229--239,
  2000.

\bibitem{Sorber2013optim}
L.~Sorber, M.~{Van Barel}, and L.~{De Lathauwer}, ``Optimization-based
  algorithms for tensor decompositions: {C}anonical polyadic decomposition,
  decomposition in rank-{$(L_r,L_r,1)$} terms, and a new generalization,''
  \emph{SIAM J. Optim.}, vol.~23, no.~2, pp. 695--720, 2013.

\bibitem{Tensorlab3}
N.~Vervliet, O.~Debals, L.~Sorber, M.~{Van Barel}, and L.~{De Lathauwer},
  ``Tensorlab 3.0,'' Available online: \url{http://www.tensorlab.net/}, Mar.
  2016.

\bibitem{Sidiropoulos2000CDMA}
N.~D. Sidiropoulos, G.~B. Giannakis, and R.~Bro, ``Blind {PARAFAC} receivers
  for {DS-CDMA} systems,'' \emph{IEEE Trans. Signal Process.}, vol.~48, no.~3,
  pp. 810--823, 2000.

\bibitem{Favier2014Overview}
G.~Favier and A.~L.~F. de~Almeida, ``Overview of constrained {PARAFAC}
  models,'' \emph{EURASIP J. Adv. Signal Process.}, vol. 2014, p. 142, 2014.

\bibitem{RanasingheBlind2025WCNC}
K.~R. Rayan~Ranasinghe, K.~Ando, H.~S. Rou, G.~T.~F. de~Abreu, and A.~Bathelt,
  ``Blind bistatic radar parameter estimation in doubly-dispersive channels,''
  in \emph{2025 IEEE Wireless Communications and Networking Conference (WCNC)},
  2025, pp. 1--6.

\bibitem{Zhou2017mmWaveTensor}
Z.~Zhou, J.~Fang, L.~Yang, H.~Li, Z.~Chen, and R.~S. Blum, ``Low-rank tensor
  decomposition-aided channel estimation for millimeter wave {MIMO-OFDM}
  systems,'' \emph{IEEE J. Sel. Areas Commun.}, vol.~35, no.~7, pp. 1524--1538,
  2017.

\bibitem{deAraujo2021JSTSP}
G.~T. de~Ara{\'u}jo, A.~L.~F. de~Almeida, and R.~Boyer, ``Channel estimation
  for intelligent reflecting surface assisted {MIMO} systems: A tensor modeling
  approach,'' \emph{IEEE J. Sel. Topics Signal Process.}, vol.~15, no.~3, pp.
  789--802, 2021.

\bibitem{deAlmeida2025BDRIS}
A.~L.~F. de~Almeida, B.~Sokal, H.~Li, and B.~Clerckx, ``Channel estimation for
  beyond diagonal {RIS} via tensor decomposition,'' \emph{IEEE Trans. Signal
  Process.}, vol.~73, pp. 4764--4779, 2025.

\bibitem{deAlmeida2026TenSIM}
A.~L.~F. de~Almeida and G.~C. Alexandropoulos, ``{{TenSIM}: Tensor-based
  channel estimation for {MIMO} systems with stacked intelligent
  metasurfaces},'' 2026, arXiv:2606.00917.

\bibitem{Magalhaes2026FRIS}
A.~L. Magalh{\~a}es, A.~L.~F. de~Almeida, and G.~C. Alexandropoulos, ``{Uplink
  channel estimation for multi-user {MISO} systems assisted by a fluid
  reconfigurable intelligent surface},'' 2026, arXiv:2605.16609.

\bibitem{Alcantara2026MIS}
D.~C. Alcantara, J.~V. de~Ara{\'u}jo, G.~T. de~Ara{\'u}jo, and A.~L.~F.
  de~Almeida, ``{Channel estimation for movable intelligent surface},'' 2026,
  arXiv:2606.00387.

\bibitem{Zhang2024ISACtensor}
R.~Zhang, L.~Cheng, S.~Wang, Y.~Lou, Y.~Gao, W.~Wu, and D.~W.~K. Ng,
  ``Integrated sensing and communication with massive {MIMO}: A unified tensor
  approach for channel and target parameter estimation,'' \emph{IEEE Trans.
  Wireless Commun.}, vol.~23, no.~8, pp. 8571--8587, 2024.

\bibitem{Luo2025AFDMtensor}
Y.~Luo, Y.~L. Guan, Y.~Ge, D.~{Gonz{\'a}lez G.}, and C.~Yuen, ``A novel
  angle-delay-{Doppler} estimation scheme for {AFDM-ISAC} system in mixed
  near-field and far-field scenarios,'' \emph{IEEE Internet Things J.},
  vol.~12, no.~13, pp. 22\,669--22\,682, 2025.

\bibitem{Chen2026AFDMtensor}
L.~Chen, Z.~Li, L.~Chen, Z.~Su, W.~Wang, and W.~Chen, ``Constrained tensor
  decomposition-based target sensing for sparse non-uniform array-enabled
  {AFDM} {ISAC} systems,'' 2026, arXiv:2607.17589.

\bibitem{Pinto2026CPTV}
E.~T.~R. Pinto, A.~L.~F. de~Almeida, and M.~Juntti, ``{Time-varying parametric
  channel estimation with {CP} decomposition tensor processing},'' 2026,
  arXiv:2605.25593.

\bibitem{Wang2026AFDMTT}
R.~Wang, C.~Pan, H.~Ren, H.~Wu, and J.~Wang, ``{Tensor train
  decomposition-based channel estimation for {MIMO-AFDM} systems with
  fractional delay and {Doppler}},'' 2026, arXiv:2603.09293.

\bibitem{Zhu2024MA}
L.~Zhu, W.~Ma, and R.~Zhang, ``{Movable antennas for wireless communication:
  Opportunities and challenges},'' \emph{IEEE Commun. Mag.}, vol.~62, no.~6,
  pp. 114--120, 2024.

\bibitem{Wong2021FAS}
K.-K. Wong, A.~Shojaeifard, K.-F. Tong, and Y.~Zhang, ``{Fluid antenna
  systems},'' \emph{IEEE Trans. Wireless Commun.}, vol.~20, no.~3, pp.
  1950--1962, 2021.

\bibitem{Hjorungnes2011}
A.~Hj{\o}rungnes, \emph{Complex-Valued Matrix Derivatives: With Applications in
  Signal Processing and Communications}.\hskip 1em plus 0.5em minus 0.4em\relax
  Cambridge Univ. Press, 2011.

\bibitem{Magnus2019}
J.~R. Magnus and H.~Neudecker, \emph{{Matrix Differential Calculus with
  Applications in Statistics and Econometrics}}, 3rd~ed.\hskip 1em plus 0.5em
  minus 0.4em\relax Wiley, 2019.

\bibitem{VanLoan1993}
C.~F.~V. Loan and N.~Pitsianis, ``Approximation with {K}ronecker products,'' in
  \emph{Linear Algebra for Large Scale and Real-Time Applications}.\hskip 1em
  plus 0.5em minus 0.4em\relax Kluwer, 1993, pp. 293--314.

\bibitem{Lawrence2005}
J.~Lawrence, G.~E. Pfander, and D.~Walnut, ``Linear independence of {G}abor
  systems in finite dimensional vector spaces,'' \emph{J. Fourier Anal. Appl.},
  vol.~11, no.~6, pp. 715--726, 2005.

\bibitem{Schmidt1986}
R.~O. Schmidt, ``Multiple emitter location and signal parameter estimation,''
  \emph{IEEE Trans. Antennas Propag.}, vol.~34, no.~3, pp. 276--280, 1986.

\bibitem{Tan1996ambig}
K.-C. Tan, S.~S. Goh, and E.-C. Tan, ``{A study of the rank-ambiguity issues in
  direction-of-arrival estimation},'' \emph{IEEE Trans. Signal Process.},
  vol.~44, no.~4, pp. 880--887, 1996.

\bibitem{Manikas1998ambig}
A.~Manikas and C.~Proukakis, ``{Modeling and estimation of ambiguities in
  linear arrays},'' \emph{IEEE Trans. Signal Process.}, vol.~46, no.~8, pp.
  2166--2179, 1998.

\bibitem{Tropp2006SOMP}
J.~A. Tropp, A.~C. Gilbert, and M.~J. Strauss, ``Algorithms for simultaneous
  sparse approximation. {P}art {I}: {G}reedy pursuit,'' \emph{Signal Process.},
  vol.~86, no.~3, pp. 572--588, 2006.

\bibitem{Roemer2010LSKRF}
F.~Roemer and M.~Haardt, ``Tensor-based channel estimation and iterative
  refinements for two-way relaying with multiple antennas and spatial reuse,''
  \emph{IEEE Trans. Signal Process.}, vol.~58, no.~11, 2010.

\bibitem{Comon2009ALS}
P.~Comon, X.~Luciani, and A.~L.~F. de~Almeida, ``Tensor decompositions,
  alternating least squares and other tales,'' \emph{J. Chemometrics}, vol.~23,
  no. 7--8, pp. 393--405, 2009.

\bibitem{Sorber2015SDF}
L.~Sorber, M.~{Van Barel}, and L.~{De Lathauwer}, ``Structured data fusion,''
  \emph{IEEE J. Sel. Topics Signal Process.}, vol.~9, no.~4, pp. 586--600,
  2015.

\bibitem{Kay1993}
S.~M. Kay, \emph{Fundamentals of Statistical Signal Processing: Estimation
  Theory}.\hskip 1em plus 0.5em minus 0.4em\relax Prentice Hall, 1993.

\bibitem{LiuSidiropoulos2001}
X.~Liu and N.~D. Sidiropoulos, ``{Cram\'er--Rao} lower bounds for low-rank
  decomposition of multidimensional arrays,'' \emph{IEEE Trans. Signal
  Process.}, vol.~49, no.~9, pp. 2074--2086, 2001.

\end{thebibliography}
\end{document}